\documentclass[11pt,letterpaper]{article}

\usepackage[margin=1in]{geometry}
\usepackage[T1]{fontenc}
\usepackage{lmodern,amsmath,amssymb,amsthm,mathtools,booktabs,array,tabularx,microtype}
\usepackage{enumitem,xcolor,tikz}
\usetikzlibrary{arrows.meta,positioning}
\usepackage[numbers,sort&compress]{natbib}
\usepackage[hyphens]{url}
\usepackage[colorlinks=true,breaklinks=true,linkcolor=blue!45!black,
            citecolor=blue!45!black,urlcolor=blue!45!black]{hyperref}
\hypersetup{pdfauthor={Chaoyang Qin, Xiaoming Sun},
            pdftitle={Improved Bounds for Deterministic Median Selection},
            pdfsubject={Worst-case comparison complexity of selection}}
\newcommand{\doi}[1]{\href{https://doi.org/#1}{doi:\begingroup\urlstyle{rm}\nolinkurl{#1}\endgroup}}
\setlist{itemsep=2.5pt,topsep=4pt}
\allowdisplaybreaks[2]
\AtBeginDocument{%
  \setlength{\abovedisplayskip}{8pt plus 2pt minus 2pt}%
  \setlength{\belowdisplayskip}{8pt plus 2pt minus 2pt}%
}
\newtheorem{theorem}{Theorem}[section]
\newtheorem{lemma}[theorem]{Lemma}
\newtheorem{proposition}[theorem]{Proposition}
\newtheorem{conjecture}[theorem]{Conjecture}
\theoremstyle{remark}
\newtheorem{remark}[theorem]{Remark}

\newcommand{\FF}{\mathcal F}
\newcommand{\LL}{\mathcal L}
\newcommand{\UU}{\mathcal U}
\newcommand{\val}{\operatorname{val}}
\newcommand{\E}{\mathbb E}
\newcommand{\Cov}{\operatorname{Cov}}
\newcommand{\Var}{\operatorname{Var}}
\newcommand{\logit}{\operatorname{logit}}
\newcommand{\T}{\mathcal T}
\newcommand{\B}{\mathcal B}
\newcommand{\ind}{\mathbf 1}
\newcommand{\file}[1]{\texttt{\detokenize{#1}}}
\newcommand{\Plan}[1]{\mathsf{#1}}
\newcolumntype{Y}{>{\raggedright\arraybackslash}X}

\title{Improved Worst-Case Comparison Bounds for Deterministic Median Selection}
\author{%
Chaoyang Qin\textsuperscript{1,2}\quad
Xiaoming Sun\textsuperscript{1,2}\\[6pt]
\small \textsuperscript{1}State Key Lab of Processors, Institute of Computing Technology,\\
\small Chinese Academy of Sciences, Beijing 100190, China\\[3pt]
\small \textsuperscript{2}School of Computer Science and Technology,\\
\small University of Chinese Academy of Sciences, Beijing 100049, China
}
\date{}
\begin{document}
\maketitle
\vspace{-2.8em}
\begin{abstract}
For odd $n$, let $M(n)$ denote the minimum worst-case number of comparisons required by a deterministic comparison-based algorithm to find the median of $n$ distinct keys. For more than two decades,
the best known asymptotic bounds were a $(2+\varepsilon)n$ lower
bound and an upper bound below $2.95n$, with a refined construction achieving roughly $2.942n$. In this note, we prove that
\[
 2.32\,n \ <\ M(n)\ \le\ 2.87520\,n + O(1)
\]
for all sufficiently large odd $n$. More precisely, the upper bound
holds for every odd $n$, while the lower bound sharpens to
$2.320004\,n - O(\sqrt{n}\ln^2(2n))$. These bounds also apply to the problem of partitioning an even number of keys into two equal halves, and our upper bound follows from a uniform bound for selecting any prescribed rank $k$. For the lower bound, we maximize a penalized entropy over
log-supermodular distributions on monotone binary labelings of the
current partial order; a single trial inequality controls both active
comparisons and the activation of small pending trees. 

Our lower bound is obtained by maximizing a penalized entropy over log-supermodular distributions on monotone binary labelings of partial orders; a single trial inequality jointly controls active comparisons and the activation of small pending trees. For the upper bound, we define an asymptotic single-center stage value, extract an additive supporting functional, and establish a strengthened recursive savings inequality that preserves forests of representatives. Both proofs reduce finite-case analyses to exact integer and rational inequalities, which are certified by accompanying verification scripts.

\end{abstract}

\section{Introduction}\label{history}
The seminal work of Blum, Floyd, Pratt, Rivest, and Tarjan~\cite{bfprt} proved half a century ago that selection for any prescribed rank can be performed with a linear number of comparisons. Nevertheless, even for the median—the most prominent case—the leading constant in the worst-case comparison complexity remains a classic open problem~\cite{knuth3,paterson96}. Since
Dor and Zwick’s $(2+\varepsilon)n$ lower bound and their sub-$2.95n$ upper bound~\cite{dzupper,dzlower}, both asymptotic bounds have remained essentially unchanged, to our knowledge; see Table~\ref{tab:history}.

We consider the standard deterministic comparison model, in which an
algorithm accesses the unknown total order on $n$ distinct keys solely
through adaptive pairwise comparisons. In this paper, we substantially tighten both the lower and upper bounds. For the lower bound, we develop a penalized-entropy adversary; for the upper bound, we introduce a single-center recursive savings framework.

\subsection{Main Results}
Write $V_k(n)$ for the minimum worst-case number of comparisons
required to return the $k$th smallest key among $n$ distinct keys.
Put $M(n) = V_{(n+1)/2}(n)$ for odd $n$. For even $n$, let $D_n$ be
the minimum worst-case number of comparisons needed to return the set
of the $n/2$ smallest keys.

\begin{theorem}[Median selection]\label{main}
For odd $n$,
\[
 \frac{\ln(1.74327)}{-\ln(0.78698)}\,n - O\!\left(\sqrt{n}\ln^2(2n)\right)
 \ \le\ M(n)\ \le\ 2.87520\,n + O(1).
\]
For even $n$, the same inequalities hold for $D_n$.
\end{theorem}

The lower coefficient lies in $(2.32000413, 2.32000414)$; in
particular, $M(n) > 2.32n$ for all sufficiently large odd $n$. Our
upper bound follows from a uniform linear bound for arbitrary ranks.

\begin{theorem}[Selection of a prescribed rank]\label{ranks}
Uniformly for $1 \le k \le n$,
\[
 V_k(n) \le 2.90130(k-1) + 2.84910(n-k) + O(1).
\]
Consequently, $V_k(n) \le 2.87520(n-1) - 0.02610\,|2k - n - 1| + O(1)$.
\end{theorem}

The second inequality follows immediately from the first by reversing
the linear order and taking the better of the two bounds.
Theorem~\ref{ranks} is of interest primarily for ranks near the
median; for ranks sufficiently far from $n/2$, considerably smaller
bounds are known (see~\cite{knuth3,dzalpha}). On the algorithmic side,
our proof establishes the existence of a fixed finite-depth stage
strategy (independent of $n$), which via Lemma~\ref{implement} yields
a uniform deterministic comparison algorithm for all $n$. Because
existence is proved non-constructively by contradiction via an
additive supporting functional, however, we do not exhibit the stage
strategy, bound its size, or estimate the resulting additive constant.

Table~\ref{tab:history} places Theorems~\ref{main} and~\ref{ranks}
alongside the principal earlier deterministic comparison bounds for
median selection.

\begin{table}[t]
\centering
\small
\caption{Principal deterministic worst-case comparison bounds for
median selection $M(n)$.}
\label{tab:history}
\begin{tabularx}{\textwidth}{@{}Yllc@{}}
\toprule
Reference & Direction & Scope / Notes & Bound on $M(n)$ \\
\midrule
Blum et al.~\cite{bfprt} & Lower & General deterministic & $\frac{3}{2}n - O(1)$ \\
Bent and John~\cite{bj} & Lower & General deterministic & $2n - o(n)$ \\
Dor, H{\aa}stad, Ulfberg, and Zwick~\cite{dhuz} & Lower & Pair-forming algorithms & $2.01n + o(n)$ \\
Dor and Zwick~\cite{dzlower} & Lower & General deterministic ($\varepsilon > 0$ fixed) & $(2+\varepsilon)n$ \\
\textbf{This work (Theorem~\ref{main})} & \textbf{Lower} & \textbf{General deterministic} & $2.320004\,n - O(\sqrt{n}\ln^2(2n))$ \\
\midrule
Blum et al.~\cite{bfprt} & Upper & General deterministic & $5.4305\,n$ \\
Sch\"onhage, Paterson, and Pippenger~\cite{spp} & Upper & General deterministic & $3n + o(n)$ \\
Dor and Zwick~\cite{dzupper} & Upper & Proved / reported (see Remark~\ref{rem:dz-row}) & $< 2.95n$ / $\approx 2.942n$ \\
\textbf{This work (Theorem~\ref{main})} & \textbf{Upper} & \textbf{General deterministic} & $2.87520\,n + O(1)$ \\
\bottomrule
\end{tabularx}
\end{table}

\subsection{Proof Ideas: What Does a Comparison Save?}

Both proofs are guided by the same question about the partial order revealed by prior comparisons: \emph{what does a comparison resolve about the median, and what savings can it produce for later steps?} Suppose we already know $a < b$
and $c < d$, and we compare $a$ with $c$. Either outcome still leaves
$\{b, d\}$ as possible candidates for the two largest keys; this overlap helps an adversary maintain uncertainty. Yet if we learn $a < c$, only one
additional comparison---between $b$ and $c$---is needed to determine the
second smallest key, since $c < d$ eliminates $d$. Thus a single
comparison can preserve a candidate cut while simplifying the
remaining selection problem. Our lower and upper bounds quantify these
two complementary aspects of the same partial-order state (we do not
claim any formal duality between the two arguments).
Table~\ref{tab:overview} summarizes the overall architectures and headline parameters of both arguments.

\paragraph{Lower bound: relaxing balance and origin of the $2.320004$ constant.}

A fundamental obstacle for entropy-based median lower bounds is that the family of perfectly balanced cuts (half zeros, half ones) is generally not closed under coordinatewise meet and join, which blocks direct application of FKG-style positive-association techniques. We overcome this
by allowing monotone binary labelings $X \in \{0, 1\}^P$ of arbitrary
weight while penalizing imbalance via a quadratic term
$-\frac{\gamma}{n}\E Y^2$. We maintain a potential whose initial value
on $n$ isolated keys is $n \ln R$ with $R = 1.74327$.
Proposition~\ref{step} shows that every comparison admits a legal
answer decreasing the total potential by at most $b = -\ln \rho$ with
$\rho = 0.78698$. Because the quadratic imbalance penalty bounds the
potential at any correct median or equal-partition leaf by
$O(\sqrt{n}\ln^2(2n))$, the number of comparisons must be at least
$(\ln R / (-\ln \rho))\,n - O(\sqrt{n}\ln^2(2n)) > 2.320004\,n - o(n)$.

To achieve this per-step drop without incurring heavy initial entropy
loss, we split the partial order into \emph{pending trees} (drawn from
eight small tree types of sizes $1, 2, 4, 8$, valued directly at
$s \ln R - (s-1)b$) and \emph{active components}. On all active sites
we maximize a single penalized entropy~\eqref{pressure} over
log-supermodular distributions $\mu$ on legal words, unary weights $w$
(four ordinary weights and two special leaf weights), and an
independent set $\mathcal{M}$ of \emph{marked} sites carrying a
conditional-variance bonus $\eta V_i$. A tiny marginal entropy
regularizer $-\epsilon \sum_i h(p_i)$ yields quantitative second-order
variation bounds on $\Cov(X_i, Y)$ and on the residual operator $\T$.
Crucially, log-supermodularity and optimality make subgraphs separated
by a chain conditionally independent (Lemma~\ref{lem:maxlaw}),
localizing the analysis of any comparison to a few sites. One unified
trial inequality (Lemma~\ref{lem:trial}) then controls active--active
comparisons, component mergers, and pending-tree activations alike,
reducing every case to finite polynomial or rational inequalities
verified by exact arithmetic.

\paragraph{Upper bound: pricing surviving relations and origin of $2.87520$.}
On the algorithmic side, the value of previously learned relations
depends on which side of a pivot survives deletion. Rather than
explicitly constructing and globally balancing an algorithm from
scratch, we define an asymptotic \emph{stage value} $\mathcal{W}(G)$
on finite partial orders $G$ that prices both survival outcomes in
advance. A stage performs comparisons and then partitions the
surviving keys into single-center \emph{clusters} $L < z < U$: once we
know on which side of the target rank the center $z$ lies, we discard
$z$ together with that side and retain the partial order on the
opposite arm. Charging a release asymmetry $\delta = 0.02610$ per
deleted key yields the implementation bound (Lemma~\ref{implement}):
whenever $\mathcal{W}(S) < u$ on a singleton $S$, we have
$V_k(n) \le un - \delta(n+1-2k) + O(1)$ uniformly in $k$. At
$u = 2.87520$, this immediately gives the asymmetric rates
$u + \delta = 2.90130$ and $u - \delta = 2.84910$ in
Theorem~\ref{ranks}.

To prove $\mathcal{W}(S) < 2.87520$ by contradiction, we fix a finite
benchmark table of target savings $\tau(G)$ (Table~\ref{tab:targets}).
If $\mathcal{W}(S) \ge 2.87520$, an additive supporting functional
$f \le \mathcal{W}$ (Lemma~\ref{dual}) produces an additive
\emph{immediate saving} $s(Z) = c_*|Z| - f(Z)$ with $c_* \ge 2.920$
that dominates every benchmark target and achieves equality on at
least one row (Lemma~\ref{critical}). At a designated center, three
ways of grouping triples and pairs give six release-gain rows; a
minimax balancing lemma (Lemma~\ref{balance}) then forces the
existence of a \emph{hard} center-release probability vector. Under
any hard vector, allocations, comparisons, and choices of
representatives for fresh centers all satisfy a single recursive
savings inequality (Proposition~\ref{prop:bellman}). Because every
cluster has a single center and each new child center forms a separate
free residue, no key is ever shared across centers. Finally, retaining
small forests of representatives sharpens Dor and Zwick's binary-product
operator $F(X,Y)$ into a stronger operator $\FF(X,Y)$ certified by
$36{,}470$ exact charge pairs (Section~\ref{forest}). For instance, at
equal input resources the basic binary-product bound~\eqref{rep} gives
$F(X, X) = X - 2.5$, whereas the first certified grid entry
$H_0 = 2.4972369$ of our forest operator gives
$\FF(X, X) \ge X - 2.4972369$ (a strict gain on the local
representative operator, distinct from the overall linear constant).
Combining $\FF$ with the Segment Test (Lemma~\ref{segments}) and exact
rational verification rules out equality on every row of
Table~\ref{tab:targets}.

\begin{table}[t]
\centering
\small
\caption{Architectural summary of the lower- and upper-bound proofs.}
\label{tab:overview}
\begin{tabularx}{\textwidth}{@{}lYY@{}}
\toprule
Aspect & Lower bound (Sections~\ref{lower}--\ref{local}, App.~\ref{app:lower}) & Upper bound (Sections~\ref{stage}--\ref{upperend}, App.~\ref{stock}) \\
\midrule
Core object & Penalized entropy potential~\eqref{pressure} over log-supermodular laws on active sites, plus $8$ pending tree types & Asymptotic stage value $\mathcal{W}$ on finite posets; additive support $f \le \mathcal{W}$ and savings $s, r$ \\
Key parameters & $R = 1.74327$, $\rho = 0.78698$, $A_0 = 1.00559$, $\eta = 0.00690$ & $u = 2.87520$, $\delta = 0.02610$, $c = 2.920$, $A = 2.9461$, $D = 2.8939$ \\
Central engine & Chain-separator conditional independence (Lemma~\ref{lem:maxlaw}) and unified trial inequality (Lemma~\ref{lem:trial}) & Minimax hard weight (Lemma~\ref{balance}), recursive savings bound (Prop.~\ref{prop:bellman}), forest operator $\FF$ \\
Finite certificate & $7$ exact-arithmetic checks ($80$ ordinary, $598$ three-site, $48$ four-site boxes, $272$ mergers, $1{,}293$ activations) & $35$ exact-arithmetic checks ($6{,}001$ grid charges, $36{,}470$ charge pairs, $18{,}286$ rooted boxes) \\
\bottomrule
\end{tabularx}
\end{table}

\subsection{Related Work}

A thorough account of the early history of minimum-comparison selection can be found in Knuth~\cite[Section~5.3.3]{knuth3} and the survey by Paterson~\cite{paterson96}. In contrast to the worst-case
deterministic setting, the average-case (and randomized) comparison
complexity of selecting the $k$th smallest key is tightly resolved at
$n + \min(k, n - k) + o(n)$---and hence $\frac{3}{2}n + o(n)$ for the
median---by the sampling algorithm of Floyd and Rivest~\cite{fr} and
the matching lower bound of Cunto and Munro~\cite{cm}.

Turning to deterministic worst-case lower bounds: after the
$\frac{3}{2}n - O(1)$ median bound of Blum, Floyd, Pratt, Rivest, and
Tarjan~\cite{bfprt}, general lower-bound techniques for selection
were developed by Pratt and Yao~\cite{py}, Hyafil~\cite{hyafil},
Fussenegger and Gabow~\cite{fg} (via a counting argument), and
Kirkpatrick~\cite{kirkpatrick}, who unified selection and set-partitioning lower bounds in a way that directly paralleling $M(n)$ and $D_n$
in Theorem~\ref{main}). For the median specifically,
Munro and Poblete~\cite{mp} raised the lower bound to
$\frac{79}{43}n \approx 1.837n$ before Bent and John~\cite{bj} proved
$2n - o(n)$ using a weighted adversary argument. Dor, H{\aa}stad, Ulfberg, and
Zwick~\cite{dhuz} reformulated that argument via weight functions and
proved a $2.01n + o(n)$ lower bound for pair-forming algorithms
(those beginning with a matching). Dor and Zwick~\cite{dzlower}
subsequently removed this restriction and established a
$(2+\varepsilon)n$ lower bound for a small fixed $\varepsilon > 0$.
Exact comparison bounds for small $n$ have also been studied computationally; see, for instance,~\cite{sea}.

On the upper-bound side, after the $5.4305n$ algorithm
of~\cite{bfprt} and early general-rank improvements such as
Yap~\cite{yap}, Sch\"onhage, Paterson, and Pippenger~\cite{spp}
introduced the factory framework to bring the leading coefficient for
median selection down to~$3$. They also showed that Frances Yao’s mediocre-selection conjecture~\cite{FYao}, if true, would imply a $2.5 n + o(n)$ upper bound for median selection\footnote{Frances Yao’s selection conjecture has recently been disproved~\cite{SunTang2026}.}. Dor and Zwick~\cite{dzupper} introduced
green factories, together with binary products, pairs, and quartets,
to prove an upper bound strictly below $2.95n$, and reported an
improved constant of roughly $2.942n$ for a more elaborate
construction; their bounds stood as the state of the art for over two decades, and their factory-based accounting framework became the standard template for upper-bound progress on median selection. They also studied deterministic worst-case upper bounds
for general ranks $\alpha n$ in~\cite{dzalpha}. Our upper bound
builds directly on the binary-product, pair, and quartet primitives
of~\cite{dzupper} while replacing factory accounting with an
asymptotic stage value, an additive support, and representative
forests.

\begin{remark}[Comparison with the $2.942$ construction in~\cite{dzupper}]\label{rem:dz-row}
For a precise benchmark against~\cite{dzupper}, consider the two
charges given in Section~9 (pp.~35--36) of the author manuscript
of~\cite{dzupper} for an upper pair combined with $r$ units of lower
pruning: namely $5/2 + 1/r$ and $1 + (r/2)(3/2 + (1+q)/16)$ with
$q = 2.4847$. As a function of $r > 0$, the first expression is
strictly decreasing and the second is strictly increasing, so the
minimum of their maximum occurs at their intersection and equals
\[
 c_{\mathrm{row}} = \frac{7 + \sqrt{21 + 8(1+q)/16}}{4}
 \in (2.942223500439, 2.942223500440).
\]
Our upper coefficient $2.87520$ lies strictly below this guarantee.
As this calculation addresses only that single step, it leaves the exact
worst-case constant of the earlier algorithm in~\cite[Section~9]{dzupper}
undetermined.
\end{remark}

\subsection{Conventions and Organization}
Throughout the paper, we orient every comparison outcome from smaller
to larger and let $P$ denote the strict transitive closure of the recorded comparison results. For any incomparable pair $x \parallel_P y$, both
possible both possible orderings extend to a linear extension of $P$; by contrast, any ordering already implied by $P$ may be inferred at zero comparison cost. Given a partial
order $P$ on $n$ keys, the minimum possible rank of a key $x$ is one
plus its number of predecessors (attained by placing all predecessors immediately before $x$), and dually its maximum possible rank is $n$ minus the number of its successors. It follows that, at any valid selection leaf, the output key must be fully ordered with respect to all other keys. In
particular, returning the $(n/2)$th smallest key together with its
$n/2 - 1$ predecessors yields the set of the $n/2$ smallest keys, so
$D_n \le V_{n/2}(n)$; both upper bounds in Theorem~\ref{main}
therefore follow directly from Theorem~\ref{ranks}. 
At any valid equal-partition leaf, every lower key must precede every upper key—otherwise some cross pair would be reversed in a linear extension. Consequently, both selection leaves and partition leaves have connected comparison graphs.

The lower-bound and upper-bound proofs are completely independent.
Sections~\ref{lower}--\ref{local} prove the lower bound in
Theorem~\ref{main}, with local polynomial checks detailed in
Appendix~\ref{app:lower}. Sections~\ref{stage}--\ref{upperend} prove
Theorem~\ref{ranks} (and hence the upper bounds in Theorem~\ref{main}),
with the finite exclusion certificate detailed in
Appendix~\ref{stock}. Section~\ref{verification} discusses how block
balance and matching counts bear on convergence and upper bounds,
respectively, and describes the scope and reproducibility of the
computations. All terminating decimals appearing in the proofs
represent exact rational numbers.

\section{An Entropy Adversary}\label{lower}
This section and Section~\ref{local} prove the lower bound in
Theorem~\ref{main}. A \emph{legal labeling} of the current partial
order $P$ is a binary word $X \in \{0,1\}^P$ satisfying $X_i \le X_j$
whenever $i <_P j$. After each comparison, the adversary selects a
new probability distribution on legal labelings. To avoid heavy
entropy loss on early comparisons we defer labeling certain small
trees, and to keep the terminal potential sublinear we penalize
imbalance on the remaining active keys. Table~\ref{tab:lower-notation}
collects the principal notation used throughout Sections~\ref{lower}
and~\ref{local} and Appendix~\ref{app:lower}.

\begin{table}[!htbp]
\centering
\small
\caption{Principal notation for the lower bound
(Sections~\ref{lower}--\ref{local} and Appendix~\ref{app:lower}).}
\label{tab:lower-notation}
\begin{tabularx}{\textwidth}{@{}lY@{}}
\toprule
Symbol & Meaning \\
\midrule
$R, \rho, b = -\ln\rho$ & Initial per-key factor ($1.74327$), step factor ($0.78698$), and per-step drop \\
$A_0, \eta, r, e_*, a, d$ & Component credit ($1.00559$), mark bonus weight ($0.00690$), and unary weight constants \\
$L_0, \epsilon, \gamma$ & Large fixed scale $L_0$; regularizer $\epsilon = L_0^{-2}$ and imbalance weight $\gamma = \sqrt{n}\,L_0^{-3}$ \\
$X_i, p_i, Y$ & Monotone bit at active site $i$, marginal $p_i = \E X_i$, and imbalance $Y = \sum_i(X_i - 1/2)$ \\
$\mu, w, W, \mathcal{M}$ & Log-supermodular law on legal words, unary weights ($W = \prod_i w_i(X_i)$), and mark set \\
$l < i < u;\; F_i, D_i, t_i$ & Anchors of marked site $i$, freedom indicator $F_i = X_u - X_l$, $D_i = \E F_i$, and $t_i = (p_i - p_l)/D_i$ \\
$V_i, J_i, G_i$ & Conditional variance $V_i = D_i t_i(1-t_i)$, mark bonus $J_i = \eta V_i$, and affine tangent $G_i$ \\
$C_{ij}, I_i, \mathcal{R}, \T$ & $\Cov(X_i, X_j)$, $\Cov(X_i, Y)$, centered score residual $\mathcal{R}$, and linear functional $\T(f) = \E[\mathcal{R}f]$ \\
$u, \Lambda, L, Z, \omega$ & Tilt parameter $u = \exp(-\gamma\E Y/n)$ (distinct from upper anchor $u$ in $l<i<u$), trial factor $\Lambda$, marginal factor $L$, mass $Z = \E L$, and adjusted weight ratio $\omega$ \\
\bottomrule
\end{tabularx}
\end{table}

\subsection{The Potential}
Throughout the lower-bound proof, fix the exact rational constants
\[
 \begin{gathered}
  R = 1.74327,\quad \rho = 0.78698,\quad b = -\ln\rho,\quad
  A_0 = 1.00559,\quad \eta = 0.00690,\\
  r = 0.667,\quad e_* = 0.68724,\quad a = 0.86250,\quad d = 0.85050.
 \end{gathered}
\]
Here $R$ sets the initial value per key, $\rho$ controls the maximum
potential drop $b = -\ln\rho$ per comparison, $A_0$ supplies a
small credit per active component, $\eta$ weights the variance bonus
on marked sites, and $r, e_*, a, d$ define the unary weights below.
For a sufficiently large constant $L_0$ independent of $n$, set
$\epsilon = L_0^{-2}$ and $\gamma = \sqrt{n}\,L_0^{-3}$.

\begin{figure}[!htbp]
\centering
\begin{tikzpicture}[
  v/.style={circle,draw=black,fill=white,inner sep=1.2pt,minimum size=13pt,font=\scriptsize},
  e/.style={-{Stealth[length=4pt,width=3.2pt]},semithick},
  lbl/.style={font=\footnotesize,align=center}
]
\begin{scope}[xshift=0cm]
  \node[v] (s0) at (0,0.8) {$0$};
  \node[lbl] at (0,-0.45) {Singleton\\($s=1$)};
\end{scope}

\begin{scope}[xshift=1.9cm]
  \node[v] (p0) at (0,0.3) {$0$};
  \node[v] (p1) at (0,1.3) {$1$};
  \draw[e] (p0) -- (p1);
  \node[lbl] at (0,-0.45) {Pair\\($s=2$)};
\end{scope}

\begin{scope}[xshift=4.2cm]
  \node[v] (q0) at (0,0.1) {$0$};
  \node[v] (q1) at (-0.55,1.0) {$1$};
  \node[v] (q2) at (0.55,1.0) {$2$};
  \node[v] (q3) at (0.55,1.9) {$3$};
  \draw[e] (q0) -- (q1);
  \draw[e] (q0) -- (q2);
  \draw[e] (q2) -- (q3);
  \node[lbl] at (0,-0.45) {$Q$ (and $Q^-$)\\($s=4$)};
\end{scope}

\begin{scope}[xshift=7.6cm]
  \node[v] (a0) at (-0.65,0.1) {$0$};
  \node[v] (a1) at (-0.15,0.85) {$1$};
  \node[v] (a2) at (-1.15,0.95) {$2$};
  \node[v] (a3) at (-1.15,1.85) {$3$};
  \draw[e] (a0) -- (a1);
  \draw[e] (a0) -- (a2);
  \draw[e] (a2) -- (a3);

  \node[v] (a4) at (0.85,0.1) {$4$};
  \node[v] (a5) at (0.35,1.65) {$5$};
  \node[v] (a6) at (1.35,0.95) {$6$};
  \node[v] (a7) at (1.35,1.85) {$7$};
  \draw[e] (a4) -- (a5);
  \draw[e] (a4) -- (a6);
  \draw[e] (a6) -- (a7);
  \draw[e,blue!60!black,thick] (a1) -- (a5);
  \node[lbl] at (0.1,-0.45) {$Q{+}Q$ with $1<5$ ($\pm$)\\($s=8$)};
\end{scope}

\begin{scope}[xshift=11.8cm]
  \node[v] (b0) at (-0.85,0.1) {$0$};
  \node[v] (b1) at (-1.35,0.95) {$1$};
  \node[v] (b2) at (-0.35,0.85) {$2$};
  \node[v] (b3) at (-0.85,1.85) {$3$};
  \draw[e] (b0) -- (b1);
  \draw[e] (b0) -- (b2);
  \draw[e] (b2) -- (b3);

  \node[v] (b4) at (0.85,0.1) {$4$};
  \node[v] (b5) at (1.35,0.95) {$5$};
  \node[v] (b6) at (0.35,1.5) {$6$};
  \node[v] (b7) at (0.85,2.2) {$7$};
  \draw[e] (b4) -- (b5);
  \draw[e] (b4) -- (b6);
  \draw[e] (b6) -- (b7);
  \draw[e,blue!60!black,thick] (b2) -- (b6);
  \node[lbl] at (0,-0.45) {$Q{+}Q$ with $2<6$ ($\pm$)\\($s=8$)};
\end{scope}
\end{tikzpicture}
\caption{The pending tree types up to order reversal (arrows point
from smaller to larger keys). The singleton and pair are self-dual,
while $Q$ and the two eight-key merges (with highlighted joining
edges $1<5$ and $2<6$) together with their reversals give eight
pending types in total.}
\label{fig:pending}
\end{figure}
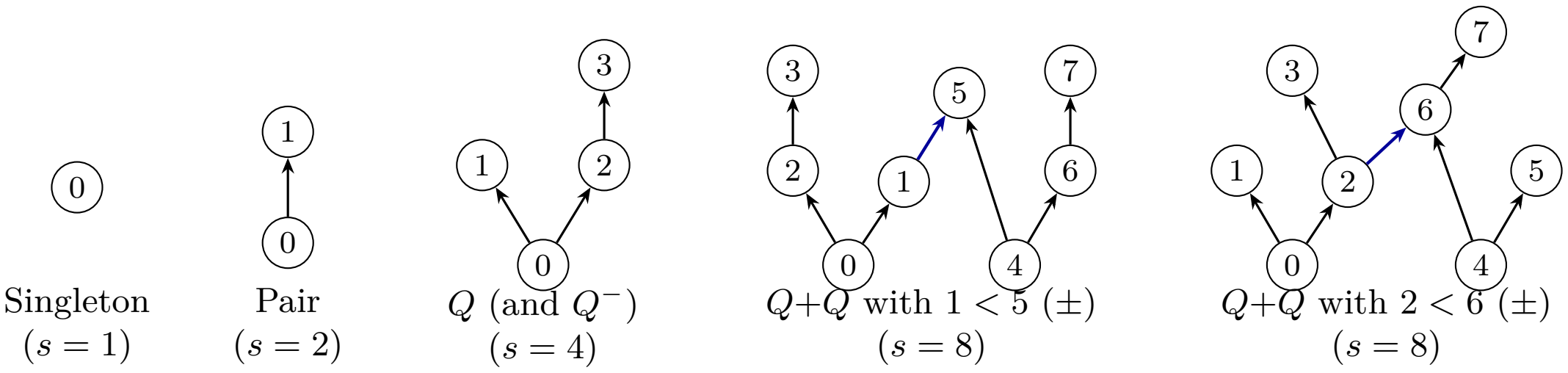

\paragraph{Pending trees and active components.}
We record a directed edge $x < y$ only when the algorithm compares
two incomparable keys. Initially every key is a singleton and is
classified as \emph{pending}. Three types of comparisons between
disjoint pending trees produce isomorphic outcomes and keep the
resulting tree pending:
\begin{itemize}
 \item comparing two singletons forms a pair $0 < 1$;
 \item comparing the smaller elements of two pairs forms the
   four-key order $Q$ with edges $0 < 1$ and $0 < 2 < 3$;
 \item in two disjoint copies of $Q$ (numbering the second copy by
   adding $4$), comparing the two copies of site~$1$ or of site~$2$
   adds the edge $1 < 5$ or $2 < 6$, respectively, up to exchanging
   the two copies.
\end{itemize}
We also allow the order reversals of these structures. Because the
singleton and pair are self-dual while $Q$ and the two eight-key
orders are not, this yields eight pending tree types in all
(Figure~\ref{fig:pending}). Any other nonredundant comparison---whether
between two pending trees, between a pending tree and an active site,
or internal to a pending tree---permanently \emph{activates} every
pending tree it touches. Consequently, a pending tree never has an
exterior edge, at most $16$ sites are activated in a single step, and
every active component contains at least three sites.

\paragraph{Potential, unary weights, and marks.}
We assign each pending tree of size $s$ the value $s\ln R - (s-1)b$,
and each active component $D$ the credit $(\ln A_0)(1 - |D|/L_0)_+$.
The remaining term of the total potential is a single maximum over all
active sites. With $p_i = \E X_i$ and $Y = \sum_i(X_i - 1/2)$ summed
over the active sites, this term is
\begin{equation}\label{pressure}
 \max_{\mu,w,\mathcal{M}}\left\{
  H(\mu) + \E\ln W - \epsilon\sum_i h(p_i)
  - \frac{\gamma}{n}\E Y^2 + \sum_{i\in\mathcal{M}} J_i
 \right\}.
\end{equation}
Here $H$ is joint entropy and $h$ is binary entropy, both in nats.
We write $W = \prod_i w_i(X_i)$ and require the law $\mu$ on legal
words (extended by zero to the full cube $\{0,1\}^m$) to be
\emph{log-supermodular}, meaning that
$\mu(x\wedge y)\mu(x\vee y) \ge \mu(x)\mu(y)$ for coordinatewise meet
and join. The six allowed unary weight pairs $(w_i(0), w_i(1))$,
indexed $0,\ldots,5$, are listed in Table~\ref{tab:weights}. A
\emph{leaf} is an active site with exactly one incident recorded
edge; its unique neighbor (its \emph{parent}) is always required to
carry an ordinary weight ($0,\dots,3$).

\begin{table}[!htbp]
\centering
\small
\caption{The six unary weight types used in~\eqref{pressure} and
their eligibility constraints.}
\label{tab:weights}
\begin{tabularx}{\textwidth}{@{}cllY@{}}
\toprule
Index & Weight pair $(w(0), w(1))$ & Type & Eligibility \\
\midrule
$0$ & $(1, r)$ & Ordinary & Any active site (unmarked) \\
$1$ & $(a, d)$ & Ordinary & Any active site (eligible for marking) \\
$2$ & $(d, a)$ & Ordinary & Any active site (eligible for marking) \\
$3$ & $(r, 1)$ & Ordinary & Any active site (unmarked) \\
$4$ & $(1, e_*)$ & Special low leaf & Leaf with a single outgoing edge ($y < x$); parent ordinary \\
$5$ & $(e_*, 1)$ & Special high leaf & Leaf with a single incoming edge ($x < y$); parent ordinary \\
\bottomrule
\end{tabularx}
\end{table}

The \emph{mark set} $\mathcal{M}$ must be an independent set in the
graph of recorded edges, and every marked site $i \in \mathcal{M}$
must carry weight~$1$ or~$2$ and have at most one incoming and at
most one outgoing recorded edge. Writing $l < i < u$ for the incident
neighbors of $i$---called its \emph{anchors}, where a missing lower
anchor is replaced by the constant $X_l \equiv 0$ and a missing upper
anchor by the constant $X_u \equiv 1$---we say that $i$ is
\emph{free} on the event $F_i \coloneqq X_u - X_l = 1$ (that is,
$X_l = 0$ and $X_u = 1$). Notice that on legal words $F_i \in \{0,1\}$,
while $F_i = 0$ forces $X_i = X_l = X_u$. Define
\[
 F_i = X_u - X_l,\quad D_i = \E F_i,\quad t_i = (p_i - p_l)/D_i,\quad
 V_i = D_i t_i(1-t_i),\quad J_i = \eta V_i,
\]
with the convention $t_i = 0$ when $D_i = 0$. Since
$0 \le V_i \le D_i/4$, each $V_i$ is continuous on the simplex of
legal laws (vanishing as $D_i \to 0$). Because $(w,\mathcal{M})$
ranges over finitely many discrete choices and the feasible set of
log-supermodular laws $\mu$ is compact, the maximum
in~\eqref{pressure} is attained. Moreover, the
affine function
\[
 G_i = \eta\bigl\{t_i^2(X_u - X_i) + (1-t_i)^2(X_i - X_l)\bigr\}
\]
satisfies $0 \le G_i \le \eta$ on legal words (since $X_u - X_i$ and
$X_i - X_l$ lie in $\{0,1\}$ and cannot both equal $1$), obeys
$\E G_i = J_i$, and under any other legal law $\mu'$ on the same
words satisfies the exact quadratic identity
\[
 \E' G_i - J_i' = \eta D_i'\bigl(t_i^2(1-t_i') + (1-t_i)^2 t_i' - t_i'(1-t_i')\bigr)
 = \eta D_i'(t_i' - t_i)^2.
\]
Here $t_i' = (p_i' - p_l')/D_i'$ whenever $D_i' > 0$.

The lower bound in Theorem~\ref{main} rests on the following one-step
invariant, which we establish in Sections~\ref{lower}--\ref{local}
and Appendix~\ref{app:lower}.

\begin{proposition}[One-step bound]\label{step}
For sufficiently large fixed $L_0$ and all sufficiently large $n$,
every comparison has a legal answer decreasing the total potential by
at most $b = -\ln\rho$.
\end{proposition}

Before proving Proposition~\ref{step}, we show how it yields the
lower bound of Theorem~\ref{main}.

\begin{proof}[Proof of the lower bound in Theorem~\ref{main}, assuming Proposition~\ref{step}]
Initially all $n$ keys are pending singletons, so the total potential
equals $n\ln R$. At any correct selection or equal-partition leaf,
the recorded comparison graph is connected by Section~\ref{history},
so for $n > \max(8, L_0)$ there are no pending trees and the
component credit vanishes; only~\eqref{pressure} remains. Every unary
weight satisfies $\max(w(0), w(1)) \le 1$, and for any marked site
(weight~$1$ or~$2$) we have $\ln a + \eta/4 = \ln(0.86250) + 0.00690/4 < 0$.
Thus $\E\ln W + \sum_{i\in\mathcal{M}} J_i \le 0$ on every legal law.

Now consider any legal word $X$ at a correct leaf. At a median leaf
(odd $n = 2m+1$), if the median bit is $0$, all $m$ smaller keys are
forced to $0$; letting $j$ count the exceptions among the $m$ larger
keys that also take value $0$, we have $m+1+j$ zeros and $m-j$ ones,
so $Y = -j - 1/2$ and hence $j \le |Y|$. Symmetrically, if the median
bit is $1$, all $m$ larger keys are $1$ and $j$ ones among the $m$
smaller keys give $Y = j + 1/2$, again with $j \le |Y|$. At an
equal-partition leaf (even $n = 2m$), either all $m$ lower keys are
$0$ (with $j$ upper keys equal to $0$, giving $Y = -j$) or all $m$
upper keys are $1$ (with $j$ lower keys equal to $1$, giving $Y = j$).
In either problem, the two cases and the locations of the $j \le |Y|$
exceptions on the opposite side uniquely determine the word $X$, so
there are at most $2\binom{\lfloor n/2\rfloor}{j}$ legal words with
$j$ exceptions.

For any $v > 0$, completing the square gives
$\gamma Y^2/n \ge vj - nv^2/(4\gamma)$. Applying the Gibbs entropy
inequality $H(\mu) + \E\ln f \le \ln\sum_X f(X)$ to $f(X) = \exp(-vj)$
therefore bounds the terminal potential by
\[
 \ln\!\left(2\sum_{j=0}^{\lfloor n/2\rfloor}\binom{\lfloor n/2\rfloor}{j}e^{-vj}\right)
 + \frac{nv^2}{4\gamma}
 \le \ln 2 + n\ln(1 + e^{-v}) + \frac{nv^2}{4\gamma}.
\]
Setting $v = \ln n$ (with $\gamma = \sqrt{n}\,L_0^{-3}$) makes this
terminal bound at most $\ln 2 + 1 + \frac{1}{4} L_0^3\sqrt{n}\ln^2 n
= O(\sqrt{n}\ln^2(2n))$. Summing Proposition~\ref{step} along the
adversary's path and dividing by $b = -\ln\rho$ gives at least
$\frac{\ln R}{-\ln\rho}\,n - O(\sqrt{n}\ln^2(2n))$ comparisons.
\end{proof}

\subsection{The Maximizing Law}
We next record three structural properties of log-supermodular laws
and of maximizers of~\eqref{pressure} that allow us to decouple
distant parts of the partial order. Part~(ii) is the classical FKG inequality~\cite{fkg}, and part~(i) is
likewise standard; we include the short self-contained proofs for
completeness.

\begin{lemma}[Properties of a maximizing law]\label{lem:maxlaw}
Let $\mu$ be a log-supermodular probability law on $\{0,1\}^m$.
\begin{enumerate}[label=(\roman*)]
 \item \emph{Marginalization:} Summing out any coordinate preserves
   log-supermodularity, as does conditioning on fixed coordinate
   values.
 \item \emph{Positive association:} Any two coordinatewise increasing
   functions on the support of $\mu$ have nonnegative covariance.
 \item \emph{Chain-separator conditional independence:} If $\mu$
   maximizes~\eqref{pressure} and a chain $U$ separates the recorded
   graph into two parts, then those two parts are conditionally
   independent given the bits of $U$. In particular, distinct active
   components are independent; marked sites are conditionally
   independent given the unmarked coordinates (even when anchors are
   shared); the conditional Bernoulli parameter of a free site
   (a mark or leaf conditioned on its anchors taking values $0$ and
   $1$) may be changed arbitrarily in $[0,1]$ while preserving
   legality and log-supermodularity; and every marked site $i$ obeys
   \begin{equation}\label{conditional}
    \E[X_i \mid X_{-i}] = X_l + t_i F_i.
   \end{equation}
\end{enumerate}
\end{lemma}

\begin{proof}
(i) Conditioning on fixed coordinate values clearly preserves the
lattice inequality. To see that summing out one bit preserves it,
consider two configurations $x, y$ on the remaining coordinates. The
equal-bit contributions $\mu(x,0)\mu(y,0)$ and $\mu(x,1)\mu(y,1)$
satisfy the inequality separately. For the cross terms, put
$u_0 = \mu(x,0)\mu(y,1)$, $v_0 = \mu(x,1)\mu(y,0)$, and
$A' = \mu(x\wedge y, 0)\mu(x\vee y, 1)$. Log-supermodularity implies
$u_0, v_0 \le A'$ and
$u_0 v_0 \le A'\mu(x\wedge y, 1)\mu(x\vee y, 0)$. If $A' > 0$,
expanding $(A' - u_0)(A' - v_0) \ge 0$ gives
$u_0 + v_0 \le A' + u_0 v_0 / A' \le A' + \mu(x\wedge y, 1)\mu(x\vee y, 0)$,
while the case $A' = 0$ forces $u_0 = v_0 = 0$.

(ii) We proceed by induction on the number of coordinates. Conditional
on all bits except one, two increasing functions are monotone on a
two-point space, so their conditional covariance is nonnegative.
Moreover, log-supermodularity implies that the conditional success
probability of the remaining bit is an increasing function of the
other coordinates; hence the conditional means of increasing
functions remain increasing on the marginal support. Every increasing
function on a support extends to an increasing function on the full
cube (taking the maximum over support points below a given point, or
the global minimum if none exist). The law of total covariance and
the induction hypothesis applied to the marginal (which is
log-supermodular by~(i)) yield positive association.

(iii) Suppose a chain $U$ separates the recorded graph into parts
$A_1$ and $A_2$. Replace $\mu$ by the law $\tilde\mu$ equal to the
product of the two marginals on $(A_1, U)$ and $(A_2, U)$, divided by
the common marginal on $U$ wherever the latter is positive. Because
the legal words on the chain $U$ are totally ordered, the meet and
join of two legal words on $U$ are simply those two words themselves,
so the denominator cancels whenever the right-hand side of the
lattice inequality is positive. Hence $\tilde\mu$ is legal and
log-supermodular, and preserves all one-site and chain marginals
(hence $\E\ln W$, $\sum_i h(p_i)$, and every mark bonus $J_i$).
Conditional positive association (parts~(i) and~(ii) applied after
fixing $U$) shows that replacing the joint law of $(A_1, A_2)$ given
$U$ by the conditionally independent product cannot increase
$\E Y^2$. Meanwhile, $H(\tilde\mu) > H(\mu)$ strictly unless $A_1$
and $A_2$ were already conditionally independent given $U$.

Taking $U = \varnothing$ yields independence of distinct components.
For a marked site $i$, deleting its anchors $\{l, u\}$ separates $i$
from the rest of the graph, and $\{l, u\}$ is a chain through $i$.
Conditional independence therefore implies that $X_i$ depends on
$X_{-i}$ only through $(X_l, X_u)$: when $F_i = 0$ legality forces
$X_i = X_l$, while on the free event $F_i = 1$ (where $X_l = 0,
X_u = 1$) the conditional mean is a constant equal to
$(p_i - p_l)/D_i = t_i$, proving~\eqref{conditional}. The same
separator argument applies to leaves (with one constant anchor),
shows that marks are conditionally independent given the unmarked
coordinates even when anchors are shared, and shows that replacing
the conditional Bernoulli parameter on a free site preserves the
lattice inequality because the site and its anchors form a chain.
\end{proof}

\subsection{Two Variation Estimates}
At a maximizer $\mu$ of~\eqref{pressure}, write
$C_{ij} = \Cov(X_i, X_j)$ and $I_i = \Cov(X_i, Y) = \sum_j C_{ij}$.
Define the centered score residual on the support of $\mu$ by
\[
 \mathcal{R} = \ln\mu - \ln W
  - \epsilon\sum_{0 < p_i < 1} X_i\logit p_i
  + \frac{\gamma}{n} Y^2 - \sum_{i\in\mathcal{M}} G_i - \text{constant},
 \qquad \logit t = \ln\frac{t}{1-t},
\]
with the additive constant chosen so that $\E\mathcal{R} = 0$, and
define the linear functional $\T(f) = \E[\mathcal{R} f]$.

Exponentially tilting $\mu$ by $\exp(s f)$ for any linear function
$f = \sum_i c_i X_i$ preserves both the support and
log-supermodularity for both signs of $s$. At $s = 0$, the first
derivative of the objective in~\eqref{pressure} is $-\T(f)$: indeed,
the quadratic identity $\E' G_i - J_i' = \eta D_i'(t_i' - t_i)^2$
shows that each mark bonus differentiates to $\Cov(f, G_i)$ (with
$D_i = 0$ remaining zero under the tilt). By optimality, $\T(f) = 0$
for every affine function $f$.

For the second derivative at $s = 0$, note that whenever $D_i > 0$,
\eqref{conditional} gives
$D_i\dot t_i = \E[f(X_i - X_l - t_i F_i)] = c_i V_i$.
The terms linear in the second derivative of the tilted law sum to
$-\T(f^2)$, the joint entropy contributes an additional $-\Var f$,
the marginal entropy penalties contribute
$+\epsilon\sum_{0<p_i<1} \Cov(f, X_i)^2 / (p_i(1-p_i))$ (since
$-h''(p) = 1/(p(1-p))$), and the nonlinear second derivative of $J_i$
contributes $-2\eta D_i \dot t_i^2 = -2\eta c_i^2 D_i t_i^2(1-t_i)^2$.
Nonpositivity of the second derivative therefore yields
\[
 \epsilon\sum_{0 < p_i < 1}\frac{\Cov(f, X_i)^2}{p_i(1-p_i)}
 \le \Var f + \T(f^2)
     + 2\eta\sum_{i\in\mathcal{M}} c_i^2 D_i t_i^2(1-t_i)^2.
\]
Specializing to $f = X_i$, we observe that $f^2 = X_i$ is affine and
hence $\T(X_i^2) = 0$, leaving an $O(1)$ right-hand side. Applying
Cauchy--Schwarz to $I_i = \sum_j C_{ij}$ together with
$\sum_j p_j(1-p_j) \le n/4$ gives $0 \le I_i = O(\sqrt{n/\epsilon})$
(nonnegativity following from Lemma~\ref{lem:maxlaw}(ii)), and hence
$\gamma I_i / n = O(L_0^{-2})$. Taking $f = X_i \pm X_j$ gives
$f^2 = X_i + X_j \pm 2X_i X_j$, so $\T(f^2) = \pm 2T_{ij}$ for
$T_{ij} = \T(X_i X_j)$; nonnegativity of the left-hand side then
yields $|T_{ij}| = O(1)$. Collecting these estimates, we have
\begin{equation}\label{matrix}
 0 \le I_i = O(\sqrt{n/\epsilon}),\qquad
 \frac{\gamma I_i}{n} = O(L_0^{-2}),\qquad |T_{ij}| = O(1).
\end{equation}

The next two lemmas use~\eqref{matrix} to average out free kernels
at marks and leaves and to pin down the conditional parameter of a
special leaf.

\begin{lemma}[Conditional averaging]\label{average}
For a marked site or leaf $i$, let $K_i H = \E[H \mid X_{-i}]$. If
$H$ depends on a bounded number of sites, then
$|\T(H) - \T(K_i H)| = O(L_0^{-2})\|H\|_\infty$.
\end{lemma}
\begin{proof}
Write $U$ for the anchors of $i$, $m = \E[X_i \mid U]$, and $Y_-$ for
the imbalance summed over sites other than $i$. Because the legal
words of $(X_i, U)$ form a chain, every function on them is affine;
since $\T$ vanishes on affine functions, $\E[\mathcal{R} \mid X_i, U] = 0$.
By Lemma~\ref{lem:maxlaw}(iii), conditional independence across $U$
makes $\ln\mu$ additive across the separator, so subtracting the
conditional means on both sides of $U$ (using
$\E[\mathcal{R} \mid X_i, U] = 0$) cancels every term except the
cross term in $Y^2$:
\[
 \mathcal{R} - K_i\mathcal{R}
 = \frac{2\gamma}{n}(X_i - m)\bigl(Y_- - \E[Y_- \mid U]\bigr).
\]
Multiplying by $H$ and averaging over $i$ first gives
$\T(H) - \T(K_i H) = \frac{2\gamma}{n}\E[\Cov(g, Y_- \mid U)]$,
where $g = K_i[(X_i - m)H]$ depends only on the remaining sites $j$
of $H$ (for fixed $U$). Changing any single remaining bit $X_j$ alters
$g$ by at most $2\|H\|_\infty$, so the functions
$2\|H\|_\infty \sum_j X_j \pm g$ are coordinatewise increasing.
Applying Lemma~\ref{lem:maxlaw}(ii) conditional on $U$ bounds
$|\Cov(g, Y_- \mid U)|$ by
$2\|H\|_\infty \sum_j \Cov(X_j, Y_- \mid U)$. Since the conditional
means of $X_j$ and $Y_-$ given $U$ are increasing on the chain $U$
(by Lemma~\ref{lem:maxlaw}(i)--(ii)), their covariance is nonnegative,
so $\E[\Cov(X_j, Y_- \mid U)] \le \Cov(X_j, Y_-) \le I_j$. Applying
\eqref{matrix} completes the proof. The same estimate permits any
fixed number of successive averages, even when anchors are shared.
\end{proof}

\begin{lemma}[Free leaf]\label{free}
For a low special leaf $y < x$ of weight~$4$, put $p = p_x$,
$\theta = \Pr(X_y = 1 \mid X_x = 1)$, and $u = \exp(-\gamma\E Y/n)$.
Then there exists $\theta' \in (0,1)$ satisfying
\[
 |\logit\theta' - \ln(e_* u^2)| \le \eta\ind_{\{x\in\mathcal{M}\}},
 \qquad
 2p(\theta - \theta')^2 \le \epsilon\ln 2 + \frac{\gamma}{n}(2I_x + 1).
\]
At $p = 0$ one may take any $\theta \in [0,1]$ (in particular
$\theta = \theta'$). Reversing all bits gives the symmetric bound for
a high special leaf of weight~$5$.
\end{lemma}
\begin{proof}
Let $\theta'$ be the projection of $\theta$ onto the closed interval
defined by the first inequality. By Lemma~\ref{lem:maxlaw}(iii),
changing the conditional probability of $X_y$ given $X_x = 1$ from
$\theta$ to $\theta'$ preserves legality and log-supermodularity.
From joint entropy, unary weight, and the linearized imbalance
penalty, this move gains $p(f(\theta') - f(\theta))$, where
$f(t) = h(t) + t\ln(e_* u^2)$. Because $f$ is strongly concave
($-f''(t) = 1/(t(1-t)) \ge 4$) and projection implies
$f'(\theta')(\theta' - \theta) = \eta\ind_{\{x\in\mathcal{M}\}}|\theta' - \theta|$,
we obtain
\[
 f(\theta') - f(\theta)
 \ge 2(\theta' - \theta)^2 + \eta\ind_{\{x\in\mathcal{M}\}}|\theta' - \theta|.
\]
After multiplying by $p$, the second term covers any loss in $J_x$
by the slope bound $|\partial J_x / \partial p_y| \le \eta$, and no
other mark bonus is affected. The marginal entropy penalty at $y$
increases by at most $\epsilon\ln 2$. Finally, by conditional
independence of $y$ given $x$, the quadratic remainder in the
imbalance penalty satisfies
\[
 \Delta\E Y^2 - 2\E Y\,\Delta\E Y
 = (\theta' - \theta)\bigl\{2I_x + p(1 - 2\theta)\bigr\}
 \le 2I_x + 1,
\]
contributing at most $\gamma(2I_x + 1)/n$. Optimality of $\mu$ yields
the stated inequality.
\end{proof}

\subsection{A Common Trial Inequality}\label{trial}
We now package the change in~\eqref{pressure} under any candidate
adversary move into a single inequality that applies uniformly to
active comparisons ($s = 0$) and pending-tree activations ($s > 0$).

A \emph{trial} specifies a legal comparison answer (if any), new
unary weights $W'$, a new mark set $\mathcal{M}'$, and a nonnegative
factor $\Lambda(X, v)$ on old active bits $X$ and the bits $v$ of
$s \ge 0$ newly activated sites, such that $\mu'(X, v) = \mu(X)\Lambda(X, v)/Z$
is a legal log-supermodular law whenever $Z \coloneqq \E L > 0$,
where
\[
 U = |v| - \frac{s}{2},\quad
 (L, A, B) = \sum_v \Lambda(X, v)\,(1, U, U^2),\quad
 \omega = u^{2U}\frac{W'}{W},\quad
 u = \exp\!\left(-\frac{\gamma\E Y}{n}\right).
\]
Here $|v|$ counts the ones in $v$, primes denote quantities under the
trial, and $G_{\mathrm{drop}}$ sums the tangents $G_i$ of all
removed marks. Any mark whose anchors change is counted as removed
and then newly added; all other persisting marks are \emph{kept}.

\begin{lemma}[Unified trial inequality]\label{lem:trial}
For any valid trial as above, the change $\Delta$ in the
potential~\eqref{pressure} satisfies, for every $z > 0$,
\begin{equation}\label{criterion}
\begin{aligned}
 Z(\Delta - \ln z)\ \ge\ &
 \E\sum_v \Lambda\bigl(1 + \ln(\omega/\Lambda)\bigr) - z
 - \T(L) - \E[L G_{\mathrm{drop}}] + Z\sum_{\mathrm{new}} J_i'\\
 &- Z\eta\sum_{\mathrm{kept}} D_i'(t_i' - t_i)^2
 - s\epsilon Z\ln 2 - \frac{\gamma}{n}\bigl\{\E B + 2\Cov(Y, A)\bigr\},
\end{aligned}
\end{equation}
with the convention $0\ln(\omega/0) = 0$.
\end{lemma}

\begin{proof}
If $Z = 0$, both sides reduce to $0 \ge -z$ (every term with
$\Lambda = 0$ vanishes). Suppose $Z > 0$, and compare the objective
of~\eqref{pressure} at $\mu' = \mu\Lambda/Z$ with its maximum at $\mu$.
Expanding the joint entropy gives
$H(\mu') - H(\mu) = \ln Z - Z^{-1}\E\sum_v \Lambda\ln\Lambda
- Z^{-1}\E[(L - Z)\ln\mu]$.
For old sites, concavity of binary entropy bounds
$-\epsilon(h(p_i') - h(p_i)) \ge \epsilon(p_i' - p_i)\logit p_i
= \epsilon Z^{-1}\E[(L - Z)X_i\logit p_i]$ (with zero contribution
when $p_i \in \{0,1\}$), while each of the $s$ new sites incurs at
most $-\epsilon\ln 2$. For the imbalance penalty, expanding
$(Y + U)^2 = Y^2 + 2YU + U^2$ and separating
$2\E Y\,\E A$ into the factor $\ln u^{2U}$ inside $\ln\omega$ leaves
$-\frac{\gamma}{n}\bigl\{Z^{-1}\E[(L - Z)Y^2] + Z^{-1}(\E B + 2\Cov(Y, A))\bigr\}$.
For the mark bonuses, each kept mark obeys
$J_i' - J_i = Z^{-1}\E[(L - Z)G_i] - \eta D_i'(t_i' - t_i)^2$ by the
quadratic identity for $G_i$, each removed mark contributes
$-J_i = Z^{-1}\E[(L - Z)G_i] - Z^{-1}\E[L G_i]$, and each new mark
adds $J_i'$. Collecting all $\E[(L - Z)\cdots]$ terms yields
$-Z^{-1}\T(L)$ (since $\E\mathcal{R} = 0$). Multiplying through by
$Z$ and applying $Z\ln(Z/z) \ge Z - z$ gives~\eqref{criterion}.
\end{proof}

Because a zero-mass trial has right-hand side $-z$ in~\eqref{criterion},
exhibiting a convex combination of right-hand sides over several
trials that is strictly positive (with mark bonuses computed
separately inside each trial) proves that at least one trial has
$Z > 0$ and $\Delta > \ln z$.

\paragraph{Enclosing probability bands.}
When $s = 0$, abbreviate $C(L) = L(1 + \ln(\omega/L))$ with $C(0) = 0$.
To bound the marginal probability $p_i$ of a site of given weight,
consider changing only its weight by ratios $(u_0, u_1)$ and taking
$L = u_{X_i}$. Since $\Delta \le 0$ at the maximizer, taking $z = 1$
in~\eqref{criterion} bounds $(1 - p_i)u_0 + p_i u_1$ above by $1$
plus any mark charge: dropping a mark costs at most
$\eta\max(u_0, u_1)/4$, while keeping it costs at most
$\eta(u_0 - u_1)^2/(16\min(u_0, u_1))$ in unnormalized units, as
follows from substituting $t' = tu_1/((1-t)u_0 + tu_1)$ into the
quadratic identity. Other retained free kernels are unaffected.
Testing the weight changes $0 \to 1$, $4 \to 1$, $1 \to 0$, and
$1 \to 2$, together with their bit reversals, yields the following
enclosing intervals for $p_i$ in order of weight index $0,\dots,5$:
\begin{equation}\label{bands}
 [0, 0.334],\quad [0.418, 0.497],\quad [0.503, 0.582],\quad
 [0.666, 1],\quad [0, 0.367],\quad [0.633, 1].
\end{equation}

\section{Local Comparisons and Activation}\label{local}
We now apply Lemma~\ref{lem:trial} to every possible nonredundant
comparison, separating comparisons between two already active keys
from comparisons that activate one or two pending trees.

\subsection{Two Active Keys}
Suppose first that both queried keys are active and the comparison
does not decrease the component credit (either both lie in the same
component, or both components already have size at least $L_0$). We
take $z = \rho$ in~\eqref{criterion}.

\paragraph{Extreme majority cutoffs.}
If both endpoints carry ordinary weights and at least one has
majority probability $\max(p_i, 1 - p_i) \ge 0.79$, we simply
condition on that majority value and declare a~$1$ the winner or
a~$0$ the loser. By~\eqref{bands}, that endpoint carries weight~$0$
or~$3$ and therefore cannot be marked, while removing a possible mark
on the other endpoint costs at most $\eta/4$. The score is therefore
at least $0.79 - \eta/4 > \rho$. When a special leaf is present, we
raise the majority cutoff to $0.812$: the conditioned endpoint can
switch to an ordinary extreme weight equal to~$1$ on its majority
label, and if the other endpoint is special we convert it to its
ordinary extreme weight at ratio at least $r/e_*$, giving a gain of
at least $\ln(0.812\,r/e_*) > \ln\rho$ directly from the form before
replacing $Z\ln(Z/z)$; otherwise a possible removed mark costs at
most $\eta/4$ in the indicator test.

\paragraph{Interior pairs and component mergers.}
For the remaining ordinary pairs, Appendix~\ref{ordinary} gives a
two-site test. One special leaf brings its parent into a three-site
test (Appendix~\ref{three}), while two equally oriented special
leaves with extreme parents require both parents in a four-site test
(Appendix~\ref{four}). In every case the strategy is identical: after
averaging the free kernels via Lemma~\ref{average}, mix trials to
cancel the interaction term in the trial density $L$ (forcing
$\T(L) = O(L_0^{-2})$) while keeping the interaction coefficient
nonnegative in the lower score table so that positive association
(Lemma~\ref{lem:maxlaw}(ii)) drops it safely.
Appendices~\ref{ordinary}--\ref{four} carry out these checks without
assuming independence.

When a comparison merges two active components and reduces the
component credit, the credit drops by at most $\ln A_0$ by the
piecewise linear form of $(\ln A_0)(1 - |D|/L_0)_+$, so we raise the
threshold in~\eqref{criterion} to $z = A_0\rho$. In this case at
least one of the two components has size smaller than $L_0$. By
component independence (Lemma~\ref{lem:maxlaw}(iii)) and the square
term in $\mathcal{R}$, any two sites $i, j$ in distinct components
satisfy $T_{ij} = 2\gamma I_i I_j / n$. On the smaller component we
have $I_i \le L_0/4$, which together with~\eqref{matrix} gives
$T_{ij} = O(L_0^{-1})$. The same estimate holds for any function on a
parent--leaf chain in each component by expanding each chain function
affinely. Appendix~\ref{merge} verifies all merging comparisons at
this elevated threshold $A_0\rho$.

\subsection{Activating Pending Trees}
When a nonredundant comparison touches one or two pending trees, we
activate $s \le 16$ new sites and set $\Lambda = \omega$ on legal
extensions and $\Lambda = 0$ elsewhere. Order restrictions and unary
factors preserve log-supermodularity. Because both $L$ and $A$ depend
on at most one old active site or one parent--leaf chain, they are
affine on the legal words of those sites, so $\T(L) = 0$. For
$1/2 \le u \le 2$ their coefficients are uniformly bounded; since
$B \le 64 L$, the last two terms of~\eqref{criterion} are
$O(L_0^{-2})$ by~\eqref{matrix}. None of the activation trials alter
retained free kernels.

Table~\ref{tab:activation} classifies the four contact types and
lists the strict inequality required in each case. Here
$\overline{Z}$ denotes a mixture of trials, $Z_i$ denotes conditional
mass given the indicated old bit, the superscript $+$ includes the
new-mark credit defined below, and $K = (R\rho)^s$.

\begin{table}[!htbp]
\centering
\small
\caption{Strict activation tests for pending trees, where
$K = (R\rho)^s$ and $s \le 16$ is the number of newly activated sites.}
\label{tab:activation}
\begin{tabularx}{\textwidth}{@{}clY@{}}
\toprule
Type & Contact configuration & Strict test required \\
\midrule
M & Two pending trees & $A_0\rho\,\overline{Z^+} > K$ \\
I & Internal to a pending tree & $\overline{Z} > K$ \\
O & Pending tree meeting an active endpoint & $c\,\overline{Z_i^+} > K$ for both old bits $i \in \{0,1\}$ \\
F & Special leaf meeting the matching end of a pair & $c\,\overline{Z_i^+} > K$ for both parent bits $i \in \{0,1\}$ \\
\bottomrule
\end{tabularx}
\end{table}

Indeed, activating two pending trees requires a potential gain of
$s\ln R - (s-1)b$ after allowing the comparison drop $b$, together
with a new component credit $\ln A_0$ (yielding the factor $A_0\rho$),
whereas activating one pending tree requires $s\ln R - sb$. In either
case the credit discrepancy from $|D|/L_0$ is at most
$16(\ln A_0)/L_0$. In type~O the contact mark, if present, is
removed; taking $c = 1 - \eta/4$ for old weights~$1, 2$ and $c = 1$
otherwise gives
$\E[(1 - G_{\mathrm{drop}})\overline{Z_X^+}] \ge c\min_i \overline{Z_i^+}$,
using the same mixture across both conditional cells.

\paragraph{New marks and extreme tilt values.}
On the middle tilt range $24/25 \le u \le 27/25$, the conditional
odds $u^2 w(1)/w(0)$ of a free site of weight~$1$ or~$2$ stay close
to $a/d$ or $d/a$, guaranteeing conditional variance strictly above
$0.248$ at both endpoints of the interval. Accordingly, in this range
the marked M and O trials greedily select, in label order, new
eligible sites of weight~$1$ or~$2$ that are nonadjacent to any
previously selected mark (with missing anchors treated as constants).
Multiplying each summand by $1 + 0.248\,\eta\sum F_i$ yields $Z^+$, a
valid lower bound on the mass plus unnormalized mark bonus that does
not change the trial law. Type~F handles a low special leaf meeting
the lower end of an arriving pair (and the reversed configuration),
as detailed in Appendix~\ref{activate}, while type~O covers all other
contacts with one active endpoint.

The finite polynomial checks cover $1/2 \le u \le 2$. Outside this
interval, we simply assign all newly activated bits $0$ when $u < 1/2$
or $1$ when $u > 2$, using ordinary weights equal to~$1$ on that
value, and let the old bit win against~$0$ or lose against~$1$.
Dividing~\eqref{criterion} by the common factor $u^{\mp s} \ge 2^s$
preserves the $O(L_0^{-2})$ error bounds, while the numerical margins
$R\rho/2 < 0.69$ and $0.69/\rho < (1 - \eta)r/e_*$ cover both the
withdrawal of an old special weight or mark and the two-tree
threshold.

\begin{proof}[Proof of Proposition~\ref{step}]
A pending merge decreases the potential by exactly $b$, and any
implied comparison costs $0$. For every other comparison, the strict
inequalities of Section~\ref{local} and Appendix~\ref{app:lower} hold
with a uniform positive margin across finitely many closed cells.
Kernel-averaging errors (Lemma~\ref{average}) and marginal or
imbalance remainders in~\eqref{criterion} are $O(L_0^{-2})$, while
the component-credit discrepancy, cross-component interaction term
$T_{ij}$, and weighted projection error in Lemma~\ref{free} (by
Cauchy--Schwarz) are $O(L_0^{-1})$. Choosing $L_0$ sufficiently large
therefore absorbs all error terms across every case.
\end{proof}

\section{From Partial Orders to Selection Trees}\label{stage}
We now turn to the upper bound (Theorem~\ref{ranks}, which also
implies both upper bounds in Theorem~\ref{main}). Suppose a key $z$
satisfies $L < z < U$ in the current partial order. Once we learn on
which side of the target rank $z$ lies, we can delete $z$ together
with that side and reuse the partial order already built on the
opposite arm. To exploit this systematically, we value both release
possibilities in advance. This section defines the resulting
asymptotic stage value $\mathcal{W}$, proves that bounding
$\mathcal{W}(S)$ yields a uniform selection algorithm
(Lemma~\ref{implement}), constructs an additive supporting functional
(Lemma~\ref{dual}), and reduces $\mathcal{W}(S) < 2.87520$ to ruling
out equality on a finite benchmark table (Lemma~\ref{critical}).
Table~\ref{tab:upper-notation} collects the principal notation used
throughout Sections~\ref{stage}--\ref{upperend} and
Appendix~\ref{stock}. Throughout the upper-bound proof, a \emph{free}
order or residue refers to surviving keys not currently attached to
any cluster center (distinct from the lower-bound terminology of
Section~\ref{lower}).

\begin{table}[!htbp]
\centering
\small
\caption{Principal notation for the upper bound
(Sections~\ref{stage}--\ref{upperend} and Appendix~\ref{stock}).}
\label{tab:upper-notation}
\begin{tabularx}{\textwidth}{@{}lY@{}}
\toprule
Symbol & Meaning \\
\midrule
$L < z < U$ & Single-center cluster with center $z$, lower arm $L$, and upper arm $U$ \\
$\delta, \lambda(b), \mathcal{W}$ & Release asymmetry $\delta = 0.02610$, registration charge $\lambda(b) = C_0\ln(2b)$, and stage value $\mathcal{W}$ \\
$f, c_*, s(Z), r(Z)$ & Additive support $f \le \mathcal{W}$, baseline $c_* \ge c = 2.920$, immediate saving $s$, and return saving $r$ \\
$A, D$ & Lower and upper deletion rates: $A = c + \delta = 2.9461$, $D = c - \delta = 2.8939$ \\
$S, P, I, J; [Z]_h$ & Chains of lengths $1, 2, 3, 4$, and balanced $h$-copy minimum tournament on roots \\
$q, Y_0, J_0, z_0$ & Benchmark prices $q = 1.0825$, $Y_0 = 2.584$, $J_0 = 3.7265$, and singleton target $z_0 = 0.04480$ \\
$p, v, w;\; u, t$ & Lower-release probability weight $p$, hard endpoints $v, w$ ($w$ also denotes a continuation cost in Section~\ref{stagevalue}), and current bounds $u, t$ \\
$\LL(k,b), \UU(k,b)$ & Weighted arm returns $pkA + (1-p)b$ (lower) and $(1-p)kD + pb$ (upper) \\
$F(X,Y), \FF(X,Y)$ & Binary-product representative operator~\eqref{rep} and forest-improved operator (Section~\ref{forest}) \\
$x, y, \sigma, H$ & Immediate savings $x = s(P)$, $y = s(I)$, $\sigma = s(S)$, and pair charge $H = 1 + x$ \\
$\Plan{B}, \Plan{C}, \Plan{N}, \Plan{A}$ & The four representative-choice plans (Section~\ref{upperend}) \\
\bottomrule
\end{tabularx}
\end{table}

\subsection{The Stage Value}\label{stagevalue}
\begin{figure}[!htbp]
\centering
\begin{tikzpicture}[
  box/.style={draw=black,rounded corners=2pt,minimum width=1.2cm,minimum height=0.6cm,font=\footnotesize,fill=gray!8},
  ctr/.style={circle,draw=blue!55!black,fill=blue!10,thick,inner sep=1.5pt,minimum size=16pt,font=\footnotesize},
  e/.style={-{Stealth[length=4pt,width=3pt]},semithick},
  lbl/.style={font=\footnotesize,align=center}
]
\begin{scope}[xshift=0cm]
  \node[box] (L) at (0,0.4) {$L$};
  \node[ctr] (z) at (0,1.5) {$z$};
  \node[box] (U) at (0,2.6) {$U$};
  \draw[e] (L) -- (z);
  \draw[e] (z) -- (U);

  \draw[e,dashed,red!65!black] (0.75,1.85) -- (2.05,2.45)
    node[midway,above,sloped,font=\scriptsize,text=red!65!black] {lower release};
  \node[lbl,anchor=west] at (2.15,2.5) {delete $L, z$;\\return $U$};

  \draw[e,dashed,blue!60!black] (0.75,1.15) -- (2.05,0.55)
    node[midway,below,sloped,font=\scriptsize,text=blue!60!black] {upper release};
  \node[lbl,anchor=west] at (2.15,0.5) {delete $z, U$;\\return $L$};

  \node[lbl] at (1.35,-0.55) {(a) Single-center cluster $L < z < U$};
\end{scope}

\begin{scope}[xshift=8.6cm]
  \node[ctr] (c) at (0,1.5) {$z^*$};
  \node[font=\scriptsize,blue!55!black,anchor=south] at (0,1.85) {product winner};

  \node[box,minimum width=0.55cm,minimum height=0.45cm] (l1) at (-2.05,2.3) {$1$};
  \node[box,minimum width=0.55cm,minimum height=0.45cm] (l2) at (-2.05,1.5) {$2$};
  \node[box,minimum width=0.55cm,minimum height=0.45cm] (l4) at (-2.05,0.7) {$4$};
  \node[font=\scriptsize] at (-2.05,0.18) {$\vdots$};
  \draw[e] (l1.east) -- (c.west);
  \draw[e] (l2.east) -- (c.west);
  \draw[e] (l4.east) -- (c.west);
  \node[lbl,font=\scriptsize] at (-2.05,2.85) {lower blocks\\($\max$-tournaments)};

  \node[box,minimum width=0.55cm,minimum height=0.45cm] (u1) at (2.05,2.3) {$1$};
  \node[box,minimum width=0.55cm,minimum height=0.45cm] (u2) at (2.05,1.5) {$2$};
  \node[box,minimum width=0.55cm,minimum height=0.45cm] (u4) at (2.05,0.7) {$4$};
  \node[font=\scriptsize] at (2.05,0.18) {$\vdots$};
  \draw[e] (c.east) -- (u1.west);
  \draw[e] (c.east) -- (u2.west);
  \draw[e] (c.east) -- (u4.west);
  \node[lbl,font=\scriptsize] at (2.05,2.85) {upper blocks\\($\min$-tournaments)};

  \node[lbl] at (0,-0.55) {(b) Binary-product center and\\dyadic blocks (Section~\ref{operator})};
\end{scope}
\end{tikzpicture}
\caption{Geometric primitives of the upper bound: (a)~a single-center
cluster $L < z < U$ and its two asymmetric releases; (b)~the binary
product of Section~\ref{operator}, where disjoint dyadic blocks of
sizes $1, 2, 4, \dots$ hang directly below and above the product
winner $z^*$.}
\label{fig:upper-mech}
\end{figure}
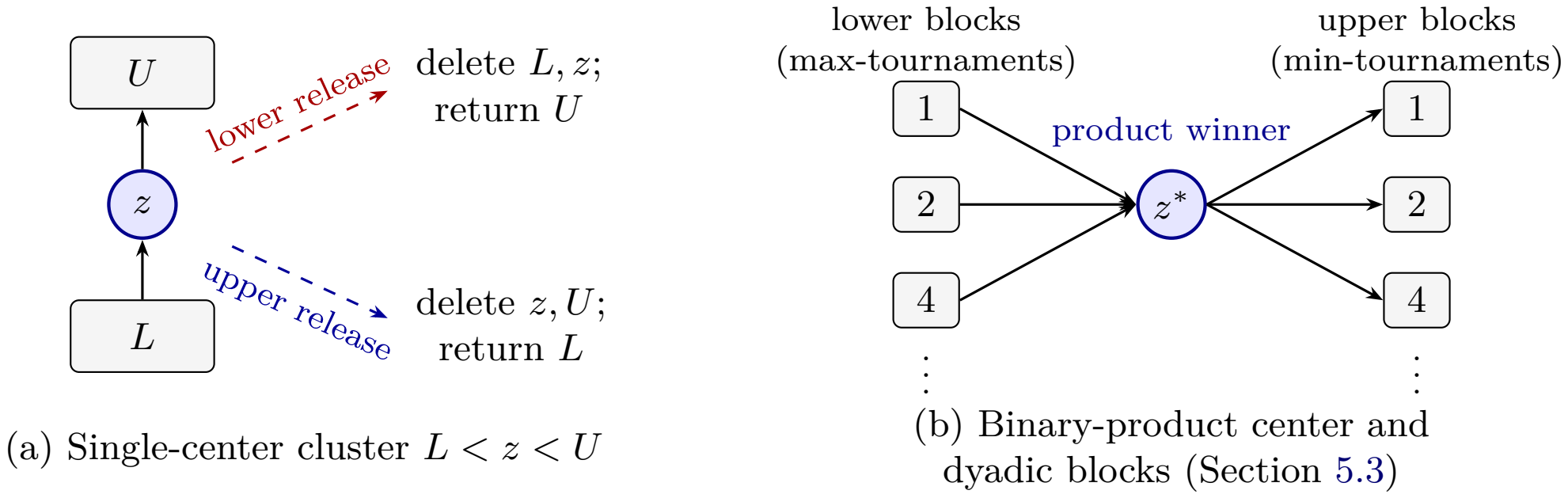

Write $G + H$ for the disjoint union of two finite partial orders,
$mG$ for $m$ disjoint copies of $G$, and $S$ for a singleton. Write
$G + x < y$ for the strict transitive closure obtained after adding
the relation $x < y$. A \emph{stage} on $G$ consists of adaptive
pairwise comparisons followed by a partition of the keys into
disjoint suborders of the form $L < z < U$, called \emph{clusters}.
Each cluster has a single \emph{center} $z$ and two possibly empty
\emph{arms} $L$ and $U$; any other partial-order relations may be
forgotten. On a \emph{lower release} we delete $L$ and $z$ and return
$U$, while on an \emph{upper release} we delete $z$ and $U$ and
return $L$ (Figure~\ref{fig:upper-mech}(a)).

Given a nonnegative continuation cost $w$ on finite partial orders
with $w(\varnothing) = 0$, we assign a cluster $L < z < U$ of total
size $b = 1 + |L| + |U|$ the \emph{terminal charge}
\begin{equation}\label{terminal}
 \lambda(b) + \max\bigl\{-\delta(1 + |L|) + w(U),\
                          \delta(1 + |U|) + w(L)\bigr\},
 \qquad \delta = 0.02610.
\end{equation}
Here $\lambda(b) = C_0\ln(2b)$ covers the amortized comparison cost
of maintaining the cluster centers, for a sufficiently large absolute
constant $C_0$ determined in Lemma~\ref{implement}.

Let $C_w(G)$ minimize, over all finite stages on $G$, the worst-case
number of comparisons plus the sum of terminal charges of its
clusters. Define the amortized stage operator $T$ by
\[
 (Tw)(G) = \inf_{m \ge 1}\frac{C_w(mG)}{m}
         = \lim_{m \to \infty}\frac{C_w(mG)}{m}.
\]
Processing two disjoint inputs separately shows that $C_w$ is
subadditive on disjoint unions, which yields existence of the limit
by division with remainder and implies that $Tw$ is subadditive on
disjoint orders. Forgetting relations shows that $Tw$ cannot increase
when relations are added, and $T$ is monotone in $w$. Setting
$K = \lambda(1) + \delta$, terminating every key immediately as a
singleton cluster yields $(Tw)(G) \le K|G|$. Consequently, the
iterates $w_0(G) = K|G|$ and $w_{h+1} = Tw_h$ decrease pointwise to a
nonnegative limit $\mathcal{W}$. Moreover, $\mathcal{W}$ is a fixed
point: $T\mathcal{W} = \mathcal{W}$. Indeed, monotonicity gives
$T\mathcal{W} \le \mathcal{W}$; conversely, any fixed stage tree on
$mG$ has finitely many leaves, so its cost under $w_h$ is at least
$m\,w_{h+1}(G)$ and converges to its cost under $\mathcal{W}$ as
$h \to \infty$. Taking $h \to \infty$ first and then taking the
infimum over trees and $m$ gives $T\mathcal{W} \ge \mathcal{W}$.

\begin{lemma}[Implementation]\label{implement}
If $\mathcal{W}(S) < u$, then
$V_k(n) \le un - \delta(n + 1 - 2k) + O(1)$ uniformly in $k$.
\end{lemma}
\begin{proof}
\emph{Finite stage schedule and telescoping.}
Choose an integer $j \ge 0$ and $\xi > 0$ such that
$w_j(S) + j\xi < u$. Starting from $(S, j)$, choose recursively for
each encountered pair $(G, h)$ with $h > 0$ a finite stage tree on a
fixed number of copies of $G$ whose amortized cost per copy under
$w_{h-1}$ is at most $w_h(G) + \xi$, and recurse on the returned
arms at depth $h - 1$, using singleton termination at depth $0$.
Because only finitely many pairs $(G, h)$ are reached, this finite
schedule bounds all group and cluster sizes by a constant independent
of $n$.

We execute this schedule on $n$ input singletons starting at depth
$j$. Whenever a full group for some $(G, h)$ forms, we run its stage
tree, register the resulting cluster centers, and upon releasing a
cluster we queue its surviving arm at depth $h - 1$. Because each key
passes through each depth at most once, the continuation charges
telescope across levels with total approximation error at most
$j\xi n$.

\medskip\noindent\emph{Selecting a safe center.}
Whenever no group is full, only $r = O(1)$ loose keys remain outside
registered clusters. Let $N$ be the number of live keys, $i$ the
current target rank among them, and $t$ the number of active centers.
Count centers plus assigned lower-arm keys in $N_0$, and centers plus
assigned upper-arm keys in $N_1$. Because every live key is either a
loose key (counted in neither), a center (counted in both), or an arm
key (counted in exactly one), we have $N_0 + N_1 = N - r + t$, and
therefore
\[
 (N_0 - i) + \bigl(N_1 - (N - i + 1)\bigr) = t - r - 1.
\]
If $t > 2(r + 1)$, then at least one of the two parenthesized
excesses exceeds $t/4$. In the first case ($N_0 - i > t/4$), choose a
center $z^*$ such that all centers strictly above $z^*$, together
with all of their assigned arm keys, account for at most $t/8$ keys.
Every remaining center $z \le z^*$ and its lower arm lie at or below
$z^*$, so at least $N_0 - t/8 > i$ live keys are at most $z^*$. Hence
$z^*$ has rank strictly greater than $i$, making an upper release at
$z^*$ safe. In the second case ($N_1 - (N - i + 1) > t/4$), reverse
the order symmetrically to perform a safe lower release, subtracting
the number of deleted lower keys from $i$.

\medskip\noindent\emph{Dyadic center classes and amortized maintenance.}
To find such a center $z^*$ cheaply, group active centers by the
dyadic upper bound $B = 2^{\lceil\log_2 b\rceil}$ on their original
cluster size $b$. Let $t_B$ be the number of centers in class $B$.
Each center in class $B$ currently accounts for at most $b \le B$
keys, so offering an extreme center in class $B$ with at most
$t_B/(8B)$ centers beyond it loses at most $(t_B/(8B))\cdot B = t_B/8$
keys within that class. Taking the most extreme offer across all
classes ensures that in every class $B$ the centers beyond the winner
are at most those beyond class $B$'s offer, losing at most
$\sum_B t_B/8 = t/8$ keys in total. We maintain both global extremes
by tournaments over the classes, placing class $B = 2^d$ at depth at
most $d + 1$ on a binary comb; each update to a class offer therefore
costs $O(1 + d) = O(\log(2B))$ comparisons.

Within a single class $B$, we rebuild the structure after every
$\max(1, \lfloor m/4\rfloor)$ updates (insertions or deletions),
where $m$ is the class size at the previous rebuild. Put
$q = \max(1, \lfloor m/(16B)\rfloor)$. If $q = 1$, we keep the
$O(B)$ centers sorted. Otherwise we partition the class recursively
at medians into ordered buckets of size at most $\lfloor q/2\rfloor$,
keeping deleted keys available as splitters, inserting new centers by
binary search, splitting any bucket at its median whenever its size
exceeds $q$, and erasing by identity. The extreme nonempty bucket can
offer any of its members, since $q \le t_B/(8B)$ whenever $q > 1$.
By linear-time selection~\cite{bfprt}, a rebuild costs
$O(m\log(2B))$ comparisons and a bucket split costs $O(q)$ after
$\Omega(q)$ insertions into that bucket; moreover, there are $O(B)$
buckets even when empty buckets are retained. Except at
initialization, the preceding epoch contained $\Omega(m)$ updates.
For a sufficiently large absolute constant $C_0$, the registration
charge $\lambda(b) = C_0\ln(2b)$ paid when a cluster is created
therefore covers all comparisons for center maintenance, including
removals and the final partial epoch.

\medskip\noindent\emph{Termination and accounting.}
Once $t \le 2(r + 1)$, only $O(1)$ live keys and unfinished clusters
remain, and we finish directly at $O(1)$ extra comparison cost. If
$N_L$ and $N_U$ denote the total numbers of keys deleted by lower and
upper releases respectively, the sum of stage comparisons and
registration charges obeys
\[
 N_{\mathrm{stage}} + \sum_{\mathrm{centers}} \lambda(b)
 + \delta(N_U - N_L)
 \le (w_j(S) + j\xi)\,n + O(1).
\]
Since $N_U - N_L = n + 1 - 2k + O(1)$ and $w_j(S) + j\xi < u$, this
establishes the claimed bound.
\end{proof}

\subsection{Additive Support}
To turn the asymptotic fixed point $\mathcal{W}$ into a finite
contradiction without invoking infinite-dimensional convex separation
over all posets, we extract an additive lower support $f \le \mathcal{W}$
by maximizing a quadratic-regularized objective over integer
multiplicities and taking a diagonal limit.

\begin{lemma}[Additive support]\label{dual}
For any finite partial order $G$, there exists a function $f$ on
finite partial orders, invariant under relabeling and additive on
disjoint unions, such that $f \le \mathcal{W}$ and
$f(G) = \mathcal{W}(G)$. Moreover, $f$ is nonincreasing under added
relations, is bounded above by the terminal charge~\eqref{terminal}
of any cluster under $\mathcal{W}$, and satisfies
\[
 f(P) \le 1 + \max\bigl\{f(P + x < y),\ f(P + y < x)\bigr\}
 \qquad (x \parallel_P y).
\]
\end{lemma}
\begin{proof}
The comparison and terminal inequalities imply $f \le \mathcal{W}$ by
induction on any stage tree, followed by repetition and
$T\mathcal{W} = \mathcal{W}$. It therefore remains to construct such
a function achieving equality at a given nonempty order $G$.

List finitely many nonempty orders $G_1 = G, \ldots, G_m$ with
$n_i = |G_i|$, and fix $-1 < \beta < \mathcal{W}(G)$. Over integer
vectors $z \ge 0$, maximize $C(z) - Q(z)$, where
\[
 C(z) = C_{\mathcal{W}}\!\left(\sum_{i=1}^m z_i G_i\right),\qquad
 Q(z) = \beta z_1 + \frac{z_1^2}{2N^2}
      + \sum_{i > 1}\left(\frac{z_i^2}{2N} - (1 + n_i^2)z_i\right).
\]
Because $C(z) \le K\sum_i n_i z_i$ grows linearly while $Q(z)$ is
strictly convex quadratic, a maximizer $z$ exists for every $N \ge 1$.
As $N \to \infty$, we must have $z_1 \to \infty$: indeed, bounded
$z_1$ yields at most $O(N)$ by completing squares in $z_2, \dots, z_m$,
whereas taking $\lfloor N^2(\mathcal{W}(G) - \beta)\rfloor$ copies of
$G$ alone yields $\Omega(N^2)$ by the infimum definition of
$\mathcal{W}(G)$.

Set $a = \nabla Q(z)$. For every fixed feasible integer step $d$,
\begin{equation}\label{change}
 C(z + d) - C(z) \le Q(z + d) - Q(z) = a \cdot d + O_d(1/N).
\end{equation}
In particular, replacing $n_i$ copies of $G$ by $n_1$ copies of $G_i$
can be achieved by sorting $n_1$ groups of $n_i$ keys and relabeling
each along a linear extension of $G_i$, at cost at most
$n_1\binom{n_i}{2}$ comparisons. Hence
$a_i \ge (n_i/n_1)a_1 - \binom{n_i}{2} - o(1)$. Because
$a_1 \ge \beta > -1$, the formula $a_i = z_i/N - (1 + n_i^2)$ forces
$z_i \to \infty$ for every $i > 1$ as well. Removing one copy of
$G_i$ in~\eqref{change} then gives $a_i \le K n_i + o(1)$, so every
coordinate $a_i$ remains uniformly bounded in
$[-O(n_i^2), K n_i + o(1)]$.

If a single comparison transforms $G_i$ into $G_j$ or $G_l$, then
$C(z) \le 1 + \max_{k \in \{j,l\}} C(z - e_i + e_k)$, so
\eqref{change} gives $a_i \le 1 + \max(a_j, a_l) + o(1)$. Splitting a
disjoint union and recombining it preserve $C$, yielding additivity
in the limit; replacing a stronger order by a weaker one cannot lower
$C$, yielding monotonicity; and removing a copy by terminating it as
a cluster gives the terminal inequality. Letting $N \to \infty$,
exhausting all finite orders, and letting $\beta \uparrow \mathcal{W}(G)$
by compactness and diagonal extraction produces the desired function
$f$, since every constraint involves finitely many coordinates and is
closed. Finally, set $f(\varnothing) = 0$.
\end{proof}

\subsection{A Simultaneous Test for Equality}\label{normalize}
Write $P, I, J$ for chains of lengths $2, 3, 4$, respectively. A
positive rooted type places its root at the minimum; a superscript
minus reverses all edges. Write $[Z]_h$ for a balanced minimum
tournament on the roots of $h$ disjoint copies of $Z$, retaining the
copies, and reverse the entire construction for the negative sign.
Define the tournament orders
\[
 \begin{gathered}
  Q = [P]_2,\quad T = [P]_4,\quad Y = [P]_8,\quad C = [P]_{16},\quad
  V = [P]_{32},\\
  R = [I]_2,\quad D_* = [I]_4,\quad U = [I]_8,\quad
  B_* = [J]_2,\quad A_* = [J]_4.
 \end{gathered}
\]
Let $W$ be the fork $0 < 1,\, 0 < 2$, let $L$ be the five-key order
$0 < 1 < 2 < 3,\, 0 < 4$, and let $E_*$ be two three-chains sharing a
common minimum. (Starred names avoid collision with the deletion
rates $A, D$ and plans below.) Table~\ref{tab:targets} lists $29$
target savings $\tau(G)$ covering $37$ oriented benchmark orders
(entries without a sign apply to both orientations); for rational
multiplicities, multiply the entire inequality by the least common
denominator.

\begin{table}[!htbp]
\centering
\small
\caption{Benchmark orders and target savings $\tau$ used in
Lemma~\ref{critical}. Entries without an explicit sign apply to both
orientations.}
\label{tab:targets}
\begin{tabular}{lr@{\qquad\qquad}lr}
\toprule
Order & $\tau$ & Order & $\tau$ \\
\midrule
$S$ & $0.04480$ & $P$ & $1.0825$ \\
$I$ & $2.584$ & $J$ & $4.11$ \\
$P + S$ & $1.133014$ & $I + P$ & $3.7265$ \\
$I + 4P$ & $7.010$ & $5I + 4P$ & $17.498$ \\
$W^+, W^-$ & $1.65,\ 1.63$ & $E_*$ & $3.96$ \\
$W^+ + 0.403P$ & $2.1675$ & $W^- + 0.575P$ & $2.358$ \\
$Q$ & $2.93$ & $Q^+ + 0.7P,\ Q^- + 0.7P$ & $3.865,\ 3.853$ \\
$L$ & $4.52$ & $R$ & $5.572$ \\
$B_*$ & $8.782$ & $D_*$ & $11.39$ \\
$T$ & $6.405$ & $Y$ & $13.24$ \\
$A_*^+, A_*^-$ & $18.365,\ 18.275$ & $U^+, U^-$ & $24.06,\ 24.04$ \\
$C^+, C^-$ & $26.68,\ 26.62$ & $V^+$ & $53.46$ \\
\bottomrule
\end{tabular}
\end{table}

\begin{lemma}[A tight order]\label{critical}
Suppose $\mathcal{W}(S) \ge 2.87520$. Then there exist a baseline
$c_* \ge 2.920$ and an additive function $s$ on finite partial
orders, nondecreasing under added relations, such that
\begin{equation}\label{compare}
 s(G) \ge \min\bigl\{s(G + x < y),\ s(G + y < x)\bigr\} - 1
 \qquad (x \parallel_G y),
\end{equation}
and such that every entry $G$ of Table~\ref{tab:targets} satisfies
$s(G) \ge c_*|G| - \mathcal{W}(G) \ge \tau(G)$, with both
inequalities holding with equality for at least one entry.
\end{lemma}
\begin{proof}
Set $c_* = \max_G (\mathcal{W}(G) + \tau(G))/|G|$ over all entries
of Table~\ref{tab:targets} (clearing rational denominators first).
The singleton entry gives $c_* \ge 2.87520 + 0.04480 = 2.920$.
Choose an additive support $f \le \mathcal{W}$ achieving equality at
a maximizing order $G$ by Lemma~\ref{dual}, and put
$s(Z) = c_*|Z| - f(Z)$.
\end{proof}

We call $s(Z)$ the \emph{immediate saving} of a free order $Z$ and
$r(Z) = c_*|Z| - \mathcal{W}(Z)$ its \emph{return saving}. Both
functions are nondecreasing under added relations, and $r$ is
superadditive on disjoint orders (because $\mathcal{W}$ is
subadditive). Hence a fractional entry in Table~\ref{tab:targets} can
be applied to many identical pieces of a single returned arm with
only $O(1)$ rounding loss on leftovers, even though it need not hold
on an isolated piece. On deleted keys we may safely replace $c_*$ by
its lower bound $c = 2.920$, giving lower and upper deletion rates
\[
 A = c + \delta = 2.9461,\qquad D = c - \delta = 2.8939,
\]
which are interchanged under order reversal. Subtracting the terminal
charge~\eqref{terminal} under $\mathcal{W}$ from
$c_*(1 + |L| + |U|)$ via Lemma~\ref{dual} and discarding the strictly
positive center contribution ($c_* + \delta$ or $c_* - \delta$)
yields the single-stage saving inequality
\begin{equation}\label{singlestage}
 s(L < z < U) \ge \min\bigl\{A|L| + r(U),\ D|U| + r(L)\bigr\} - \lambda(b).
\end{equation}

\section{A Recursion for Savings}\label{products}
Starting from the tight additive saving $s$ of Lemma~\ref{critical},
this section converts single-center comparisons, arm allocations, and
choices of representatives into one recursive savings inequality
(Proposition~\ref{prop:bellman}), and then strengthens the
representative operator by retaining small forests of representatives
(Section~\ref{forest}).

\subsection{Three Ways to Group Pairs and Triples}\label{rows}
Put $q = 1.0825$, $Y_0 = 2.584$, and $J_0 = 3.7265$. On either arm of
a cluster we may mark $a$ disjoint triples $I$ and $b$ disjoint pairs
$P$. Up to an additive rounding loss of at most $0.006$ over the
entire arm, their combined return saving is at least
\begin{equation}\label{envelope}
 \min_{i \in \{2.584,\, 2.592,\, 2.644\}}\bigl\{ai + bj(i)\bigr\},\qquad
 j(i) = \max\bigl\{J_0 - i,\ (17.498 - 5i)/4\bigr\}.
\end{equation}
Concretely, the three $(i, j(i))$ pairs are $(2.584, 1.1445)$,
$(2.592, 1.1345)$, and $(2.644, 1.0825)$. Indeed:
\begin{itemize}
 \item If $5b \le 4a$, write $b = 4m + t$ with $0 \le t < 4$. Forming
   $m$ groups $5I + 4P$ and $t$ groups $I + P$ leaves $a - 5m - t$
   triples $I$, losing $0.002t \le 0.006$ relative to the first row
   $(2.584, 1.1445)$.
 \item If $4a \le 5b$ and $b \le a$, forming $a - b$ groups $5I + 4P$
   and $5b - 4a$ groups $I + P$ attains the second row
   $(2.592, 1.1345)$ exactly.
 \item If $b \ge a$, matching all $a$ triples to pairs leaves $b - a$
   pairs and attains the third row $(2.644, 1.0825)$ exactly.
\end{itemize}
We apply this grouping to the marked pieces only once per arm.

\subsection{A Fixed Weight at a Center}
A \emph{procedure} at a designated center performs comparisons among
a free input order $G$ and the center. At each leaf reached after $h$
comparisons, it partitions the input keys into two arms $L, U$
assigned to the center and a free residue $R$. For an arm $V$, let
$r_i(V)$ evaluate any marked triples and pairs using row $i$
of~\eqref{envelope} and price the remaining unmarked pieces by $r$.
Put $d = h + s(G) - s(R)$, and record the six release gains (three
rows per release):
\begin{equation}\label{gain}
 A|L| + r_i(U) - d,\qquad D|U| + r_i(L) - d.
\end{equation}
Repeated procedure calls at the same designated center share only
that center, and each input key is assigned to exactly one arm or one
free residue. By superadditivity of $r$ and~\eqref{envelope}, summing
the gains~\eqref{gain} row by row across calls and taking the
minimum over the six totals gives a valid lower bound on the net
saving in~\eqref{singlestage}, up to $O(1)$ rounding loss and the
logarithmic registration charge.

Call a probability vector on the six rows \emph{available} if some
finite procedure guarantees a strictly positive weighted gain on
every leaf branch, and call the remaining vectors \emph{hard}. By
continuity of linear weights, the set of available vectors is open;
hence on any compact subset of available vectors, finitely many
procedures suffice with a uniform positive margin.

\begin{lemma}[Balancing]\label{balance}
Suppose that for every probability vector on the six rows, one of
finitely many procedures guarantees weighted gain at least
$2\epsilon > 0$. Then in $m$ rounds we can guarantee a cumulative
gain of at least $\epsilon m - O(\sqrt{m})$ in every row.
\end{lemma}
\begin{proof}
Let $z \in \mathbb{R}^6$ track the cumulative deficits against a
target gain of $\epsilon$ per round. At each round, choose a
procedure that achieves weighted gain at least $2\epsilon$ against
weights proportional to $z_+$ (or uniform weights when $z_+ = 0$).
The resulting deficit increment $\Delta_z$ then satisfies
$z_+ \cdot \Delta_z \le 0$ and has bounded norm. Summing the
elementary inequality
$\|(z + \Delta_z)_+\|^2 \le \|z_+\|^2 + 2z_+ \cdot \Delta_z + \|\Delta_z\|^2$
over $m$ rounds yields $\|z_+\| = O(\sqrt{m})$, proving the claim.
\end{proof}

There must exist at least one hard probability vector. Otherwise,
compactness of the probability simplex yields a finite family of
procedures satisfying Lemma~\ref{balance}. Applying them at a single
fresh center over $m$ rounds (starting with enough copies of each
input order, where unused copies cancel by additivity of $s$, and
following minimizing answers in~\eqref{compare}) would produce a
cumulative gain of $\epsilon m - O(\sqrt{m})$, exceeding the initial
$s(S)$ plus the $O(\log m)$ registration charge for large $m$ and
contradicting~\eqref{singlestage}.

Write $p \in [0, 1]$ for the total probability weight placed on the
three lower-release rows, and call $p$ \emph{hard} if some hard
vector projects to $p$. Define $v$ to be the smallest hard
$p \ge 1/2$, and define $w$ symmetrically after order reversal
(which interchanges $A$ and $D$ and maps $p$ to $1 - p$), setting an
endpoint to $1$ if no hard weight exists in that half. Because the
projected set of hard weights is compact, any endpoint strictly below
$1$ is itself hard in its own frame, and every probability vector
with $1 - w < p < v$ is available. Fix an actual hard vector
projecting to a hard $p$. Conditional on a release of positive total
weight, a marked triple has price equal to the conditional mean $i$
of the three row indices, and by convexity of $j(\cdot)$ a marked
pair has price at least $j(i)$. Because the two conditional means for
the two releases may differ, we allow $i$ to range over the full
interval $[Y_0, J_0 - q]$; a zero-weight release may use any row.

\subsection{One Recursive Inequality}\label{operator}
Consider a finite plan $\pi$, evaluated either freely (with no parent
center) or at a designated parent center with a fixed hard vector
projecting to $p$. For an arm of $k$ keys with certified return
bound $b$, define the weighted lower- and upper-arm values
\[
 \LL(k, b) = pkA + (1 - p)b,\qquad
 \UU(k, b) = (1 - p)kD + pb.
\]
Let $g \le s$ be any valid lower bounds on immediate savings. We
evaluate $\pi$ backwards from its leaves via the operator
$\val_g(\pi)$ defined by
\begin{equation}\label{bellman}
 \val_g(\pi) =
 \begin{cases}
  \sum_R g(R) + \sum \LL(k, b) + \sum \UU(k', b') & \text{allocation},\\
  \min(V_-, V_+) - 1 & \text{comparison},\\
  \FF(V_L, V_H) & \text{choice of a representative},
 \end{cases}
\end{equation}
where $V_-, V_+$ are the values of the two comparison outcomes and
$V_L, V_H$ are defined below. At every leaf, we use only certified
return bounds on disjoint pieces of one arm (and only free residues
in a free plan), and every comparison must include both outcomes even
when they are isomorphic.

\paragraph{The representative rule.}
At a representative node, select a key $z$ in the current partial
order. A \emph{lower allocation} assigns $l$ keys at or below $z$
(including $z$) to a fresh child center, leaving a residual plan of
value $V_l$; an \emph{upper allocation} assigns $u$ keys at or above
$z$ (including $z$) to that fresh center, leaving a residual plan of
value $V_u$. Assume that a balanced maximum tournament on the lower
representatives yields return saving $r_l$ per piece up to bounded
loss per dyadic block, and symmetrically a balanced minimum
tournament on the upper representatives yields $r_u$ per piece, with
$Al > r_l$ and $Du > r_u$. Set
\[
 V_L = vAl + (1 - v)r_l + V_l,\qquad V_H = wDu + (1 - w)r_u + V_u.
\]
For the combining operator $\FF$ in~\eqref{bellman}, one may use the
binary-product function
\begin{equation}\label{rep}
 F(X, Y) = \min(X, Y) - 1
           - \max_{j \ge 0}\frac{3 + j - |X - Y|}{2^j + 1},
\end{equation}
or the forest-improved operator constructed in Section~\ref{forest}.
Each residual plan uses only relations inherited from the current
order (including relations to the original parent center), while the
fresh child center and its arms form a separate free residue; thus no
key is ever shared across two centers.

\begin{proposition}[Recursive savings bound]\label{prop:bellman}
Let $\pi$ be a finite plan starting from an input order $G$ disjoint
from any parent center, evaluated with valid lower bounds $g \le s$
either freely or at a fixed hard vector. Then
\[
 s(G) \ge \val_g(\pi).
\]
Moreover, disjoint plans add; a group repeated on many copies may use
its worst value per input over complete outputs (with bounded
leftovers); and for $G = mZ + U$, the left-hand side is
$m\,s(Z) + s(U)$, so an auxiliary input $U$ is charged only once.
\end{proposition}

\begin{proof}[Proof of Proposition~\ref{prop:bellman}]
We prove by structural induction on $\pi$ that for any fixed
$\varepsilon > 0$ and large $n$, executing $\pi$ on $n$ copies with
identical parent relations realizes a total value of at least
$n(\val_g(\pi) - \varepsilon) - O(1)$ before subtracting the input
price $n\,s(G)$ (charging any further auxiliary inputs at their
immediate savings).

At an allocation leaf, we apply the certified bounds to the actual
multiplicities, rounding down any rational groupings at $O(1)$ total
loss. At a comparison node, we execute each subplan on the copies
receiving the corresponding answer; the two bounded losses still sum
to $O(1)$. At a representative node, we reserve a small fraction of
$\varepsilon$ for the residual plans and prove the claim for
$X = V_L$ and $Y = V_H$ with these allowances deducted.

Observe that $F(X, Y)$ in~\eqref{rep} is the infimum of
$(2^j X + Y - 3 - j)/(2^j + 1) - 1$ and their reflections in $(X,Y)$.
Thus $F$ is nondecreasing, concave, and commutes with adding the same
constant to both arguments. Fix any $b < F(X, Y)$ and set
$x = X - 1 - b$ and $y = Y - 1 - b$. Then
$\min(2^j x + y, x + 2^j y) > 3 + j$ for all $j \ge 0$, forcing
$x, y > 0$. Assume without loss of generality that $x \le y$ (the
case $x > y$ is symmetric). If $x > 2$, take $j = 0$ and
$t = a = d = 1.5$. Otherwise choose $j \ge 0$ with $1 < 2^j x \le 2$
and choose $t \in [1, 2]$ slightly below $2^j x$ so that
$a = 2^{-j}t < x$ and $d = 3 + j - t < y$.

We now build the binary product of Dor and Zwick~\cite{dzupper}. At
each level we compare distinguished keys of two equal subproducts,
selecting either the minimum or maximum according to a prescribed
word read bottom up. The final distinguished key becomes the fresh
child center. Including this winner, the certified lower
representatives form a maximum tournament of size $2^{\#\max}$, and
the upper representatives form a minimum tournament of size
$2^{\#\min}$: a maximum step merges the two lower structures while
retaining only its winner's upper structure, and conversely. The
blocks hanging directly from the center on each side consequently
have sizes $1, 2, 4, \dots$ (Figure~\ref{fig:upper-mech}(b)), so any
requested counts up to $H_0$ on each side can be fulfilled by taking
disjoint blocks according to their binary digits.

Within a fully pruned lower block, the number of severed edges to
saved subproducts increases by $1$ at each minimum level and doubles
at each maximum level. Dividing by the retained count bounds the
severed-edge cost per lower representative by
\[
 \sum_{\text{minimum levels}}
 2^{-\#\{\text{preceding maximum levels}\}},
\]
and symmetrically for the upper side with minimum and maximum
exchanged. Reading the binary digits of $t - 1$ after the binary
point---using $\min$--$\max$ for $1$ and $\max$--$\min$ for $0$---yields
geometric sums $t$ and $3 - t$; prepending $j$ maxima gives the pair
$(a, d)$ above. Truncating after $\lceil\log_2(H_0 + 1)\rceil$
complete two-letter blocks does not increase either sum, and leaves a
full product of $O(H_0^2)$ keys. After taking the requested blocks,
we keep all intact subproducts, refill vacant slots with fresh copies,
and recompute only the missing internal nodes. Contracting all saved
subproducts shows that if $n_L, n_H$ representatives were taken,
$b_0$ whole blocks were left, and $e_0$ edges were severed inside
chosen blocks, then the refill tree has $1 + n_L + n_H + b_0 + e_0$
leaves. Hence the refill comparison cost beyond one comparison per
taken representative is at most $a n_L + d n_H + O(\log H_0)$.

\paragraph{Balancing the allocations at the child center.}
At any child-center weight $p' \ge v$, playing the lower allocation
(whose residual value $V_l$ is common to both child releases because
the parent weight is fixed) and subtracting $b$ for the copy and
$1 + a$ for refill achieves weighted gain at least
$X - b - 1 - a > 0$. Symmetrically, for $p' \le 1 - w$, the upper
allocation gives weighted gain at least $Y - b - 1 - d > 0$. Both
strict estimates persist on open neighborhoods of $[v, 1]$ and
$[0, 1 - w]$, and the remaining compact subset of the probability
simplex is covered by finitely many available procedures using
disjoint auxiliary inputs.

Fix $H_0$ sufficiently large, independently of $n$. At the product
winner we run $H_0$ rounds of Lemma~\ref{balance}. Each chosen
allocation repeats its two guaranteed gains across the three rows of
the corresponding release, while each auxiliary procedure runs
immediately, supplies six observed gains, and leaves its free residue
outside the new cluster. We can therefore tally the final counts
$n_L, n_H$ before extracting the dyadic blocks. By~\eqref{singlestage},
the net value realized by one batch---including promised residual
values, registration, rounding, refill, and the winner's copy (whose
other keys may be left free since $s \ge 0$)---is at least
\[
 b(1 + n_L + n_H) + \epsilon' H_0
 - O\!\left(\sqrt{H_0} + \log(2H_0) + 1 + |b|\right)
\]
for some $\epsilon' > 0$.

We repeat batches as long as a full refill is possible; each batch
consumes at least the winner's copy, while initialization and the
final unused product cost $O(H_0^2)$, a constant for fixed accuracy.
Summing the batch inequalities first and then executing each residual
plan once on its total accumulated population at the original parent
incurs each residual bounded loss only once. Because $b$ may approach
$F(X, Y)$ from below, this completes the induction. Finally, a strict
excess $\val_g(\pi) > s(G)$ in a free plan contradicts~\eqref{compare}
by additivity of $s$, whereas at a hard vector it produces a finite
procedure with strictly positive weighted gain, contradicting
hardness.
\end{proof}

\subsection{Retaining a Forest of Representatives}\label{forest}
We now sharpen $F(X, Y)$ by allowing small forests of representatives
with common resources $X, Y$ to be compared before committing to a
fresh center. For a forest $T$ of $k$ representatives, let $g_T(X, Y)$
be the supremum of valid finite lower estimates starting from
$kF(X, Y)$. Put $\FF(X, Y) = g_S(X, Y)$, set $g_\varnothing = 0$, and
add estimates over disjoint trees. The two internal operations
of~\eqref{bellman} yield the recursion
\[
 g_T \ge \max\left\{\frac{g_{D(T, i)} - 1}{2},\
   \FF\bigl(|L|X + g_{T - L},\ |H|Y + g_{T - H}\bigr)\right\}.
\]
Here $D(T, i)$ joins two copies of $T$ by comparing their sites $i$
(with isomorphic outcomes), while $L$ and $H$ are subsets containing
$i$ that support maximum and minimum tournaments at $i$, respectively;
their tournament levels concatenate directly with those of the outer
binary product, and the remaining components retain their parent
relations and are processed on the actual counts left over. Our data
use sizes $1, 2$, and $4$ (for size~$4$, two comparable nonroot sites
supply the match away from the root). Every occurrence of a supremum,
including in an inner $\FF$, is approximated from below by a finite
plan.

Reversing the auxiliary trees exchanges $X$ and $Y$. Each $g_T$ is
nondecreasing, bounded above by $k\max(X, Y)$, and shifts by $ka$
when both arguments shift by $a$. In particular, for $T = S$ we have
\[
 \FF(X, Y) = \min(X, Y) - h(|X - Y|),
 \qquad h(d) \coloneqq -g_S(d, 0),
\]
where $h : [0, \infty) \to \mathbb{R}$ is nonincreasing and
$1$-Lipschitz. Setting $C_T = -g_T(d, 0)$ and
$J(x, y) = \max(x, y) + h(|x - y|)$, the two upper-cost bounds become
$(1 + C_{D(T, i)})/2$ and $J(C_{T - L} - |L|d, C_{T - H})$. Starting
from $F$ and the conservative tree cost $4k$, the script
\file{outlet57/bound.py} performs $58$ sweeps on $[0, 6]$ at mesh
$10^{-4}$, interpolating by taking the smaller of the left mesh cost
and the right mesh cost plus the distance to the right (applied even
at a mesh point in the final readout). Because every update uses only
previously certified upper bounds, no convergence assumption is
required. The checker \file{returns106/hooks.py} verifies all
$6{,}001$ values $H_j \ge h(d_j)$ at $d_j = j/1000$. In particular, at
$d_0 = 0$ the first entry $H_0 = 2.4972369$ certifies
$\FF(X, X) \ge X - 2.4972369$, strictly improving on the
binary-product bound $F(X, X) = X - 2.5$ from~\eqref{rep}.

For any $j$, we obtain the valid \emph{charge pair}
$(a, b) = (H_j, H_j + d_j)$, meaning that
$\FF(X, Y) \ge \min(X - a, Y - b)$ for all $X, Y$. Indeed, if
$Y - X \ge d_j$, monotonicity gives
$\FF(X, Y) = X - h(Y - X) \ge X - H_j$; if $0 \le Y - X < d_j$,
$1$-Lipschitzness gives $h(Y - X) \le H_j + d_j - (Y - X)$ and hence
$\FF(X, Y) \ge Y - H_j - d_j$; and if $Y < X$, we have
$\FF(X, Y) = Y - h(X - Y) \ge Y - h(0) \ge Y - (H_j + d_j)$.

Certified charge pairs can be reflected to $(b, a)$ or transformed to
$(a + 1, (b + 1)/2)$. To verify the latter, compare two
representatives and keep the smaller: the lower allocation leaves the
other copy, whereas the upper allocation uses both. Given a previous
bound $s'$, the new bound is $(\min(X + s' - a, 2Y - b) - 1)/2$,
which halves any positive shortfall below
$\min(X - a - 1, Y - (b + 1)/2)$. Four rounds of this transformation
and dominance pruning yield $36{,}470$ undominated charge pairs up to
reflection.

\begin{lemma}[Segment test]\label{segments}
Let $X, Y, c$ be separately affine functions on a box. To prove
$\FF(X, Y) > c$ throughout the box, it suffices to cover every closed
segment joining two corner images under $(X - c, Y - c)$ (including
single points) by the open quadrants $(a, \infty) \times (b, \infty)$
of certified charge pairs.
\end{lemma}
\begin{proof}
By multilinear interpolation, the image of the box under
$(X - c, Y - c)$ lies in the convex hull of its corner images. From
any point in this convex hull, moving in direction $(-1, -1)$ hits
the boundary along a segment joining two corner images. Because $\FF$
is nondecreasing and commutes with diagonal translation, the claim
follows. On each segment, every charge pair covers an open interval,
so the check reduces to linear inequalities in one variable.
\end{proof}

\section{Excluding Equality}\label{upperend}
We now apply Proposition~\ref{prop:bellman} and Section~\ref{forest}
to rule out equality on every row of Table~\ref{tab:targets}. This
section introduces the elementary tests, the four representative
plans, the nine-key closing cascade, and the singleton exclusion;
Appendix~\ref{stock} rules out the remaining benchmark orders.

\subsection{Inputs to the Recursion}
Reversing the linear order interchanges signs and swaps $A$ with $D$;
we then evaluate $s$ on the reversed input without assuming symmetry.
A \emph{test} compares a key with the designated center, calling it
\emph{low} or \emph{high} according as it lies below or above the
center. Write $u, t$ for current lower bounds on the two hard
endpoints (initially $v, w$), and abbreviate
\[
 x = s(P),\quad y = s(I),\quad \sigma = s(S),\quad
 2\sigma \le x \le 1 + 2\sigma,\quad H = 1 + x.
\]
In the positive frame, dividing the tournament targets $C^-, U^-, A_*^-$
and $V^+, U^+, A_*^+$ of Table~\ref{tab:targets} by the numbers of
keys, pairs, triples, and four-chains they contain gives the dyadic
return vectors
\[
 r^- = (26.62/32,\, 26.62/16,\, 24.04/8,\, 18.275/4),\quad
 r^+ = (53.46/64,\, 53.46/32,\, 24.06/8,\, 18.365/4),
\]
which are exchanged on order reversal. For a retained chain of length
$j \in \{1, 2, 3, 4\}$, put
$l_j = juA + (1 - u)r^-_j$ and $h_j = jtD + (1 - t)r^+_j$, writing
$l = l_1$ and $h = h_1$. Grouping dyadic blocks on their actual roots
realizes these prices by Table~\ref{tab:targets}; an upper rooted
quartet likewise earns $4h$. For example, choosing the middle key of
$I$ takes a pair and leaves a singleton in either direction, giving
$y \ge F(2l, 2h) + \sigma$. Write $s_0 \le \sigma \le S_1$, put
$z_0 = 0.04480$ for the singleton target, and set
$L_p = \LL(1, z_0)$, $E_p = \UU(1, z_0)$, and $C_p = \UU(2, q)$.

\paragraph{Direct tests.}
Testing the middle key of a three-chain $I$ and then one neighbor
gives
\[
 M(p) = \min_{0 \le j \le 3}\bigl\{\LL(j, b_j) + \UU(3 - j, b_{3-j}) - 2\bigr\},
 \qquad b = (0, z_0, q, Y_0).
\]
When only the last keys (\emph{tips}) of several copies remain
unclassified, compare two tips and test the smaller against the
center: if it is low, return the other tip to the pool; otherwise
both tips are high and form an upper pair earning $C_p$. With $r$
keys already low and $k$ tips, the value when $j$ tips are low is
therefore
\begin{equation}\label{tips}
 \LL(r + j, b_j) + (k - j)C_p/2 - k - j,
\end{equation}
where $b_j$ prices the low group. This charges two tests per low tip
and two per high pair, with at most one unmatched tip. For instance,
testing a three-chain from its smaller end yields exits
$\UU(3, Y_0) - 1$, $L_p + C_p - 2$, or (after two low answers)
\eqref{tips} at $(r, k) = (2, 1)$ with $b = (q, Y_0)$ less the two
initial tests.

For pairs $P$, test the smaller end first. After a low answer, pool
pieces known to lie below the center except at their maximum. For two
pooled pieces of size $j$ ($j \in \{2, 4, 8\}$), compare their maxima
and test the smaller maximum: if high, assign both maxima above the
center (earning $C_p$) and the two remainders below; if low, combine
them, except at $j = 8$ where we emit the full low eight-key
tournament $T$ and keep the other piece. By induction, a pending
piece of size $j$ has incurred $3j/2 - 2$ tests. Including the
initial high exit as $j = 1$ gives the per-pair value
\begin{equation}\label{flow}
 P_*(p) = \min\left\{\frac{\LL(8, 6.405) - 12}{4},\
  \min_{j \in \{1, 2, 4, 8\}}\frac{\LL(2j - 2, 2c_j) + C_p - 3j + 2}{j}\right\},
\end{equation}
where $c = (0, z_0, 1.133014, 4.159 + z_0)$ in increasing order of
$j$. Indeed, removing the maximum from a pooled piece of size
$j \in \{2, 4, 8\}$ keys leaves $j - 1$ keys---namely $S$, $P + S$,
or $Q + P + S$ (and the initial $j = 1$ high exit leaves nothing
below)---so combining two pieces doubles the low remainder to $2c_j$. For a quartet
with one pair, the joint bound gives
$3.853 + 0.3(1.0825) > 4.159$ by grouping in tens; the full eight is
the four-pair tournament $T$. At most one unfinished piece per size
contributes $O(1)$ loss in total. Only the $j = 1$ term decreases in
$p$, and it equals $x$ at $u_0(x) = (2D - 1 - x)/(2D - q)$. Thus
$P_*(p) > x$ excludes every hard weight in $[p, u_0(x))$ in either
frame.

For the \emph{quartet opening}, compare the smaller ends of two pairs
to obtain $a < b,\, a < c < d$, and test $c$. If $c$ is high, return
the free pair $a < b$ immediately; otherwise test $b$ and $d$. Before
subtracting the two input pairs, the resulting branch values are
$C_p + x - 2$ and $\LL(j, b'_j) + (4 - j)E_p - 4$ for
$j \in \{2, 3, 4\}$ with $b' = (q, 1.63, 2.93)$.

\subsection{Four Plans for Choosing Representatives}
We next describe four representative-choice plans, retaining their
labels $\Plan{B}, \Plan{C}, \Plan{N}, \Plan{A}$ from the accompanying
verification scripts. Plans $\Plan{B}$, $\Plan{C}$, and the cases
$m > 0$ of $\Plan{N}$ use auxiliary pairs $X < b < c'$ lying above
the designated parent center $X$. Such pairs are prepared by testing
the smaller key of a free pair against $X$: each success costs
$H = 1 + x$, and we require $L_p + \sigma > H$ so that each failure
creates a strict surplus. For fixed group size, stopping after $Cn$
failures on $n$ inputs (for large fixed $C$) ensures that the failure
surplus covers all unfinished work. Within a single procedure at $X$,
intact pairs are reused first: if $d$ pairs are issued and $r$ are
restored, the net charge is $H(d - r)$, and restored pairs stay
available at $X$ without receiving free-residue credit. In large
fixed groups of size $g$, at most $O(g)$ pairs are held at a time, so
the final discrepancy is $O(g)$ and rounding costs $O(1/g)$ per
input. For an upper $j$-key order combined with $m$ additional upper
pairs at joint return bound $K$, write
$U(j, K, m) = \UU(j + 2m, K) - mH$.

Table~\ref{tab:plans} summarizes the inequalities obtained from
Proposition~\ref{prop:bellman} for all four plans; key names in the
last column refer to the constructions immediately below. To exclude
a hard weight $p$ (the lower-release weight of $X$), each branch
value must strictly exceed its cost.

\begin{table}[!htbp]
\centering
\small
\caption{Branch values, costs, and representative sites for
Plans~$\Plan{B}, \Plan{C}, \Plan{N}, \Plan{A}$ under
Proposition~\ref{prop:bellman}. A pair $(d, e)$ in the Value column
denotes $\FF(d, e)$; key names follow the plan descriptions below.}
\label{tab:plans}
\begin{tabular}{llll}
\toprule
Plan and outcome & Value & Cost & Site \\
\midrule
$\Plan{B}$, $f < b$ & $(l + H,\ h_3)$ & $1 + H + \sigma$ & $f$ \\
$\Plan{B}$, $b < f$ & $U(3, K, m)$ & $1 + H + \sigma$ & --- \\
$\Plan{C}$, $b < a$ & $(l + U(4, G, 0.7),\ h_3 + H)$ & $1 + H + y$ & $d$ \\
$\Plan{C}$, $a < b$ & $(l_3 + H,\ h + \FF(2l + H, h_3 + \sigma))$ & $1 + H + y$ & $f, a$ \\
$\Plan{N}$, $b$ high & $(2l + U(3, B_m, m),\ 4h + E_p) + \sigma$ & $2 + 2y$ & $a$ \\
$\Plan{N}$, $b$ low, $a$ high & $L_p + (l + \UU(4, 2.93),\ h_4 + E_p)$ & $3 + 2y$ & $d$ \\
$\Plan{A}$, $a$ low & $(2l + x,\ 2h + L_p + \sigma)$ & $2 + 2x$ & $b$ \\
$\Plan{A}$, $a$ high & $(l + \UU(3, i),\ 2h + \UU(2, j(i)))$ & $2 + 2x$ & $e$ \\
\bottomrule
\end{tabular}
\end{table}

\paragraph{Plans $\Plan{B}$ and $\Plan{C}$.}
In Plan~$\Plan{B}$, compare a free singleton $f$ with $b$ in an
auxiliary pair $X < b < c'$. If $f < b$, select $f$ as representative:
its lower allocation restores the pair $(b, c')$, while its upper
allocation takes the three-chain $f < b < c'$. If $b < f$, we obtain
an upper fork and apply the joint fork row of Table~\ref{tab:targets}
with $(m, K) = (0.403, 2.1675)$ in the positive frame or
$(0.575, 2.358)$ in the negative frame.

In Plan~$\Plan{C}$, compare $b$ with the middle key of a three-chain
$d < a < f$. If $b < a$, select $d$: its lower allocation leaves the
upper quartet $b < c',\, b < a < f$ above $X$ (valued by $G = 3.865$
or $3.853$ in the respective frames), while its upper allocation
takes $d < a < f$ and restores the pair. If $a < b$, select $f$: its
lower allocation takes $d < a < f$ and restores the pair, while its
upper allocation takes $f$ alone; on the remaining residue we then
select $a$, whose two allocations take $d < a$ (restoring the pair)
or $a < b < c'$ (leaving $d$ free).

\paragraph{Plan $\Plan{N}$.}
Compare the middle keys of two three-chains $d < a < f$ and
$b < c' < e$, naming the result $a < c'$. Test $b$ against $X$, and
if $b$ is low test $a$.
\begin{itemize}
 \item If $b$ is high, select $a$: the lower allocation takes $d < a$,
   leaving $b < c' < e$ high above $X$ and $f$ free (giving $+\sigma$),
   while the upper allocation takes the four-key order
   $a < f,\, a < c' < e$, leaving $b$ high above $X$ and $d$ free
   (again $+\sigma$). On the lower allocation, combine $b < c' < e$
   with $m \in \{0, 1, 4\}$ auxiliary upper pairs at joint return
   bound $B_m = Y_0, 3.7265, 7.010$.
 \item If $b < X < a$ (three comparisons so far), assign $b$ to the
   lower arm of $X$ and choose $d$ as representative for a fresh
   child product. On its lower side take only $d$, leaving the
   quartet $a < f,\, a < c' < e$ above $X$; on its upper side take
   the four-key chain $d < a < c' < e$, leaving $f$ above $X$. Both
   allocations partition all six keys, and comparing representatives
   is already accounted for inside the product cost.
 \item If both $b$ and $a$ are low, test $c'$ for a total cost of
   $4 + 2y$. A low answer gives a lower quartet with two tips, while
   a high answer gives $L_p + C_p$ together with a lower pair and one
   tip. Either return the tips immediately at $\sigma$ each, or pool
   them by position and outcome using~\eqref{tips} at $(4, 2)$ and
   $(2, 1)$ with low-group prices $(2.93, J_0, 2Y_0)$ and $(q, Y_0)$
   (one low tip on the quartet leaves a triple and a pair, while two
   low tips give two triples).
\end{itemize}

\paragraph{Plan $\Plan{A}$.}
Compare the larger ends of two pairs to obtain $a < b < c',\, e < c'$,
and test $a$. If $a$ is low, select $b$: taking $a < b$ leaves a free
pair, while taking $b < c'$ leaves $a$ below $X$ and $e$ free. If $a$
is high, select $e$: taking $e$ alone leaves $a < b < c'$ above $X$,
while taking $e < c'$ leaves $a < b$ above $X$. We mark the resulting
parent triple or pair for the envelope~\eqref{envelope}, so the
inequality must hold for every $i \in [Y_0, J_0 - q]$ with
$q = 1.0825$. (The weaker rule $j(i) = J_0 - i$ uses only $I + P$.)

\subsection{The Last Comparison on a Nine-Key Order}\label{finish}
Define the five-key order $M_5$ by edges $0 < 1 < 3 < 4,\, 2 < 3$,
and extend it to the nine-key order $X_9$ by adding
$1 < 5 < 7 < 8,\, 6 < 7$. Put $i' = s(I)$, $m' = s(M_5)$, and
$t' = s(X_9)$. In this subsection, let $i, m, t_9$ denote proposed
strict upper caps on $i', m', t'$, respectively (distinct from the
row price $i$ of Plan~$\Plan{A}$). Comparing corresponding positions
in two copies---which always gives isomorphic outcomes---produces
three cascading tests:
\begin{align}
 \FF(2l + x,\, h + i) &> 1 + 2x,\nonumber\\
 \FF(l_3 + i,\, h + m) &> 1 + 2i,\nonumber\\
 \FF(l + t_9,\, h_4 + m + s_0) &> 1 + 2m.\label{caps}
\end{align}
Specifically, we compare position~$0$ of $P$, position~$1$ of $I$, or
position~$1$ of $M_5$, naming the copy with the smaller answer first;
the chosen representatives are the short leaf of the quartet,
position~$2$ of the first three-chain, and position~$0$ of the second
five-key order, leaving residues $(P, I)$, $(I, M_5)$, and
$(X_9, M_5 + S)$, respectively. The first inequality forces $i' < i$.
In either subsequent inequality, decreasing the input saving by
$\Delta \ge 0$ lowers the right-hand cost by $2\Delta$ while lowering
only one argument by $\Delta$; by monotonicity and translation
invariance of $\FF$, the argument containing the next unknown saving
must drop by more than $2\Delta$. Hence $m - m' > 2(i - i')$ and
$t_9 - t' > 2(m - m')$. Whenever $i' \le i$ is already known, we may
begin directly at the second inequality.

Next, compare position~$5$ of $X_9$ with a singleton. For the two
outcomes, taking the singleton itself as representative yields lower
and upper chain lengths $(4, 1)$ and $(1, 4)$ and residues
$(2I, X_9)$ and $(X_9, M_5 + S)$, respectively. When
$\sigma \le S_1$, the two resulting contradicting tests are
\begin{equation}\label{last}
 \FF(h - 1 - S_1,\, l_4 + 2i - t_9 - 1 - S_1) > 0,\qquad
 \FF(l - 1 - S_1,\, h_4 + m - t_9 - 1) > 0,
\end{equation}
where the second expression cancels the actual singleton cost against
the returned singleton, and we have used $2i' - t' \ge 2i - t_9$ and
$m' - t' \ge m - t_9$.

When no upper bound on $\sigma$ is available, compare position~$5$ of
two copies of $X_9$ and label the result $O$ with $5 < 14$. Delete
vertex~$6$ to obtain $E$, or vertices $6, 7, 8$ to obtain $F'$,
compacting the remaining indices in order. Choosing representatives
$5$ of $F'$, $6$ of $E$, and $6$ of $O$ yields respective lower and
upper residues $(I + X_9, 2M_5 + S)$, $(I + X_9 + S, F')$, and
$(E, F')$, with chain lengths $(3, 4)$, $(4, 2)$, and $(1, 3)$.
Subtracting $2t'$ gives the sufficient contradiction
\begin{equation}\label{twins}
 \begin{split}
  b_0 &= \FF(l_3 + i - t_9,\, h_4 + 2m + s_0 - 2t_9),\\
  b_1 &= \FF(l_4 + i - t_9 + s_0,\, 2h + b_0),\qquad
  \FF(l + b_1,\, h_3 + b_0) > 1.
 \end{split}
\end{equation}
The script \file{cone26/orders.py} certifies all residue embeddings
and chain lengths above by transitive closure.

\subsection{A Common Endpoint Argument}\label{lastsingle}
To tighten one or both endpoint lower bounds $(u, t)$ toward a target
pair, we advance them monotonically along a continuous path segment.
On each moving coordinate we evaluate an exclusion test at the
displayed weight using the current lower bounds for the child
endpoints. If the true hard endpoint pair $(v, w)$ entered the
interior of the segment, the first contact point would exhibit a hard
weight strictly below $1$ at which the test guarantees strictly
positive gain, a contradiction. To certify the target endpoints we
therefore need only exclude contact before the end of the segment;
the final endpoint itself may remain hard.

For Plan~$\Plan{A}$, set $p = u$ in the moving frame. Both arguments
on the low branch increase along the path, while both arguments on
the high branch decrease (both for motion of $u$ alone and for
simultaneous equal increments), because $3D - i > A - r^-_1$ and
$2r^+_1 > j(i)$. It therefore suffices to check the low branch at the
start of the segment and the high branch at the end, covering the two
linear pieces of~\eqref{envelope} by the open charge intervals of
Section~\ref{forest}.

\paragraph{Excluding the singleton row.}
Suppose $\sigma = z_0 = 0.04480$; then $x \le d = 1 + 2z_0 = 1.08960$.
First apply the quartet opening up to $0.605$ in both frames, and
continue by the pair flow~\eqref{flow} up to $u_0(d)$. Plan~$\Plan{B}$
then simultaneously advances the endpoints to $(0.79550, 0.79956)$.
Advance the first endpoint by Plan~$\Plan{A}$ to $0.80128$, and then
use Plan~$\Plan{A}$ to reach the common terminal endpoints
\[
 (v_*, w_*) = (0.80868,\ 0.81546).
\]
For this final move we follow the path
$(\max(v_0, v_* - s),\, \max(w_0, w_* - s))$ as $s$ decreases to $0$,
where $(v_0, w_0)$ are the current lower bounds, so each moving side
sees the opposite side rise at speed $0$ or $1$. Both Plan~$\Plan{A}$
tests are weakest at $x = d$ (because the cost has slope~$2$ in $x$
while a single residual pair contributes slope at most~$1$). At
$(v_*, w_*)$, the cascade~\eqref{caps} and closing tests~\eqref{last}
hold strictly at $(i, m, t_9) = (2.67126, 5.31523, 10.58458)$ with
$s_0 = S_1 = z_0$. The script \file{bellman.py} verifies all of these
inequalities. The same terminal endpoints $(v_*, w_*)$ will also
serve for $P + S$ and $P$ in Appendix~\ref{frontier}.

\begin{proof}[Proof of Theorem~\ref{ranks}]
The singleton row of Table~\ref{tab:targets} is excluded above, and
Appendix~\ref{stock} excludes all remaining rows via
Proposition~\ref{prop:bellman}. Lemma~\ref{critical} therefore
implies $\mathcal{W}(S) < 2.87520$, and Lemma~\ref{implement} yields
$V_k(n) \le 2.87520n - 0.02610(n + 1 - 2k) + O(1)
= 2.90130(k - 1) + 2.84910(n - k) + O(1)$.
\end{proof}

\section{Conclusion}\label{verification}
We have improved both asymptotic bounds for deterministic median
selection in the worst-case pairwise comparison model, establishing
\[
 2.320004\,n - O\!\left(\sqrt{n}\ln^2(2n)\right)
 \ \le\ M(n)\ \le\ 2.87520\,n + O(1)
\]
for odd $n$, the same bounds for equal partitioning $D_n$ of even
sets, and the uniform rank-$k$ upper bound of Theorem~\ref{ranks}.

Larger families of pending trees, new local bonuses, or sharper
correlation estimates may strengthen the lower bound. For the upper
bound, it remains open how far the representative-forest method can
be pushed and how to obtain an explicit strategy with a moderate
additive constant. Formal verification of the analytical arguments
and finite certificates in Lean is currently underway.

\subsection{Block Balance and Matching Counts}\label{sec:conjecture}
How many comparisons can one save by knowing in advance how the
smallest keys are distributed among prescribed blocks? We examine two
complementary promise problems: a block-balance promise that governs
the convergence of $M(n)/n$ along odd sizes, and a matching-count
promise whose asymptotic irrelevance would imply
$M(n) \le 2.5n + o(n)$.

Let $s \ge 2$ be even and $t \ge 1$. Set aside one distinguished key
$x$, and partition the remaining $ts$ keys into $t$ prescribed blocks
of size $s$. Promise that in the unknown total order on the $ts$ block
keys (ignoring $x$), the global lower half of size $ts/2$ contains
exactly $s/2$ keys from each block; no restriction is placed on $x$.
Let $B_t(s)$ denote the minimum worst-case number of deterministic
comparisons (allowing comparisons across blocks) required to return
both the median of all $ts + 1$ keys and the set of $ts/2$ keys
strictly below it. Because an unrestricted median tree on $s + 1$ keys
must certify its answer against every other key
(Section~\ref{history}), we have $B_1(s) = M(s + 1)$ and
$B_t(s) \le M(ts + 1)$ for all $t \ge 1$.

\begin{conjecture}[Asymptotic invariance under block balance]\label{conj:block}
As $s \to \infty$ through even integers, the per-key comparison saving
from the block-balance promise vanishes uniformly in the number of
blocks:
\[
 \Delta_s \coloneqq \sup_{t \ge 1}\frac{M(ts + 1) - B_t(s)}{ts}
 \ \longrightarrow\ 0.
\]
\end{conjecture}

From an information-theoretic standpoint, the block-balance promise
reduces the logarithm of the number of legal input orders by
$\log_2\binom{ts}{ts/2} - t\log_2\binom{s}{s/2} \le t\log_2(s + 1) = o(ts)$
bits, though a sublinear information loss does not by itself imply a
sublinear comparison saving. Letting the block size $s$ grow is
essential: for $s = 2$, comparing within each of the $t$ pairs
($t$ comparisons), finding the largest lower endpoint and the smallest
upper endpoint ($2t - 2$ comparisons), and comparing $x$ with these
two keys (at most $2$ comparisons) gives $B_t(2) \le 3t$, and hence
$B_t(2)/(2t) \le 1.5$. Combined with Theorem~\ref{main}, this forces
$\Delta_2 > 0.82 > 0$, showing that fixed small blocks can save a
linear number of comparisons.

\begin{proposition}[Subadditivity and convergence]\label{prop:block-equiv}
Put $\underline{C} = \liminf_{n \to \infty} M(n)/n$ and
$\overline{C} = \limsup_{n \to \infty} M(n)/n$, taken over odd $n$.
\begin{enumerate}[label=(\roman*)]
 \item For every even $s \ge 2$ and all $t, u \ge 1$,
   $B_{t+u}(s) \le B_t(s) + B_u(s) + 1$. Consequently, the limit
   \[
    b_s \coloneqq \lim_{t \to \infty}\frac{B_t(s)}{ts}
    = \inf_{t \ge 1}\frac{B_t(s) + 1}{ts}
   \]
   exists.
 \item The limit
   $C_{\mathrm{blk}} \coloneqq \lim_{s \to \infty,\, s\text{ even}} b_s
   = \sup_{s \ge 2,\, s\text{ even}} b_s$ exists, obeys
   $C_{\mathrm{blk}} \le \underline{C} \le \overline{C}$, and
   satisfies the unconditional identity
   \[
    \lim_{\substack{s \to \infty\\ s\text{ even}}} \Delta_s
    = \overline{C} - C_{\mathrm{blk}}.
   \]
 \item In particular, Conjecture~\ref{conj:block} holds if and only
   if $M(n)/n$ converges along odd $n$ and its limit equals
   \[
    \lim_{\substack{n \to \infty\\ n\text{ odd}}} \frac{M(n)}{n}
    = C_{\mathrm{blk}}
    = \sup_{\substack{s \ge 2\\ s\text{ even}}}
      \inf_{t \ge 1}\frac{B_t(s) + 1}{ts}.
   \]
\end{enumerate}
\end{proposition}

\begin{proof}
(i) Partition $t + u$ blocks into two groups of $t$ and $u$ blocks,
and solve each group separately using the same distinguished key $x$,
at cost at most $B_t(s) + B_u(s)$. For group $j \in \{1, 2\}$, let
$L_j^*$ and $U_j^*$ be its lower and upper halves without $x$, and put
$l_j = \max L_j^*$ and $h_j = \min U_j^*$. Its returned median is
$m_j = \min(h_j, \max(l_j, x))$, and its returned lower set $S_j$
equals $(L_j^* \setminus \{l_j\}) \cup \{x\}$ if $x < l_j$ (in which
case $m_j = l_j > x$ and $x \in S_j$) and equals $L_j^*$ otherwise
(with $m_j = x$ if $l_j < x < h_j$, or $m_j = h_j < x$ if $x > h_j$).
Thus, without any extra comparisons, we recover $L_j^*$ (replacing $x$
in $S_j$ by $m_j$ whenever $x \in S_j$) and learn whether $m_j > x$,
$m_j = x$, or $m_j < x$.

Because the block-balance promise places all of $L_1^* \cup L_2^*$
below all of $U_1^* \cup U_2^*$, the global lower half without $x$ is
$L^* = L_1^* \cup L_2^*$, with endpoints $l = \max(l_1, l_2)$ and
$h = \min(h_1, h_2)$ satisfying $l < h$ (so $l_1 < h_2$ and
$l_2 < h_1$). In particular, $m_1 > x$ and $m_2 < x$ cannot occur
simultaneously (as $h_2 < x < l_1$ contradicts $l_1 < h_2$), and
symmetrically for $m_2 > x$ and $m_1 < x$. Checking the cases
$x < l$, $l < x < h$, and $x > h$ shows that the global median
$m = \min(h, \max(l, x))$ equals $\max(m_1, m_2)$ if either $m_1 > x$
or $m_2 > x$, and equals $\min(m_1, m_2)$ otherwise. Computing $m$
uses one comparison between $m_1$ and $m_2$ when both lie on the same
strict side of $x$, and zero comparisons otherwise. Finally, the
global lower set is $(L^* \setminus \{m\}) \cup \{x\}$ if $m > x$, and
$L^*$ otherwise. Hence $B_{t+u}(s) + 1 \le (B_t(s) + 1) + (B_u(s) + 1)$,
and subadditivity yields the existence and infimum formula for $b_s$.

(ii) First, for any even $S \ge s$, put $r = \lfloor S/s\rfloor$ and
note that $S - rs$ is even. Given $rt$ blocks of size $s$ (plus $x$)
satisfying the $B_{rt}(s)$ promise, group them into $t$ super-blocks
of $r$ blocks each and pad every super-block with $(S - rs)/2$ known
keys strictly smaller than all real keys (including $x$) and
$(S - rs)/2$ known keys strictly larger than all real keys. The
resulting $t$ super-blocks of size $S$ satisfy the $B_t(S)$ promise,
comparisons involving sentinel keys cost zero, and deleting the low
sentinels recovers the real answer; thus $B_{rt}(s) \le B_t(S)$.
Dividing by $tS$ and letting $t \to \infty$ gives
$b_S \ge (rs/S)b_s \to b_s$ as $S \to \infty$, proving that
$C_{\mathrm{blk}} = \lim_{s \to \infty,\, s\text{ even}} b_s
= \sup_{s \ge 2,\, s\text{ even}} b_s$ exists.

Next, padding an odd-size instance by equal numbers of known small and
large keys shows that $M(n)$ is nondecreasing along odd $n$. For any
fixed even $s$, every odd $n \ge s + 1$ lies between consecutive
values $ts + 1$ and $(t + 1)s + 1$ whose ratio tends to~$1$, so
$M(ts + 1)/(ts)$ has the same $\liminf$ and $\limsup$ as $M(n)/n$
along all odd $n$, namely $\underline{C}$ and $\overline{C}$. From
$B_t(s) \le M(ts + 1) \le B_t(s) + ts\,\Delta_s$, dividing by $ts$ and
letting $t \to \infty$ gives
$b_s \le \underline{C} \le \overline{C} \le b_s + \Delta_s$,
and hence $C_{\mathrm{blk}} \le \underline{C} \le \overline{C}$ and
$\overline{C} - b_s \le \Delta_s$. Conversely, since
$B_t(s) \ge ts\,b_s - 1$ for all $t \ge 1$ by~(i), putting
$N = ts + 1$ gives
\[
 \Delta_s
 \le \sup_{\substack{N \ge s + 1\\ N\text{ odd}}}\frac{M(N)}{N - 1}
     - b_s + \frac{1}{s}.
\]
Letting $s \to \infty$ through even integers yields
$\lim_{s \to \infty,\, s\text{ even}} \Delta_s
= \overline{C} - C_{\mathrm{blk}}$.

(iii) Since $C_{\mathrm{blk}} \le \underline{C} \le \overline{C}$, we
have $\overline{C} - C_{\mathrm{blk}} = 0$ if and only if
$\underline{C} = \overline{C} = C_{\mathrm{blk}}$.
\end{proof}

\paragraph{What is one count worth?}
Return to the pairs $a < b$ and $c < d$ from the introduction. If the
two smallest keys lie in different pairs, then the second smallest is
$\max(a, c)$, whereas if they lie in the same pair, it is
$\min(b, d)$. Thus a single bit tells us which comparison to make.

More generally, fix a perfect matching on $2m$ initially unordered
keys and a target rank $1 \le k \le m$. Before the first comparison,
an oracle announces only the number $r$ of pairs wholly contained in
the set of the $k$ smallest keys. Let $V_k^{\mathrm{match}}(2m)$ be
the optimal worst-case number of deterministic comparisons required
to select rank~$k$, maximized over all feasible announcements
$0 \le r \le \lfloor k/2 \rfloor$. For $k = m$, the case $r = 0$
recovers the pair-balance promise of Conjecture~\ref{conj:block} at
$s = 2$ (without the extra key $x$); although $r = 0$ alone requires
only $2m - 1$ comparisons, $V_k^{\mathrm{match}}(2m)$ takes the worst
case over all feasible counts $r$. Define the asymptotic per-key
saving
\[
 \Delta_{\mathrm{match}} \coloneqq \limsup_{m \to \infty}
 \max_{1 \le k \le m}\frac{V_k(2m) - V_k^{\mathrm{match}}(2m)}{2m}.
\]

\begin{conjecture}[Matching-count conjecture]\label{conj:matching}
Announcing the number of matched pairs inside the $k$ smallest keys
saves at most a sublinear number of comparisons uniformly in $k$; that
is, $\Delta_{\mathrm{match}} = 0$.
\end{conjecture}

Although announcing $r \in \{0, \dots, \lfloor k/2 \rfloor\}$ reveals
at most $\log_2(m + 1) = O(\log m)$ bits of information, we currently
have no computational or structural evidence for
Conjecture~\ref{conj:matching} beyond this information-theoretic
heuristic; as with Conjecture~\ref{conj:block}, we pose it to frame a
concrete target for future work. The next proposition shows how any
upper bound on $\Delta_{\mathrm{match}}$ translates into an upper
bound on $\overline{C}$ (note that it improves on Theorem~\ref{main}
only if $\Delta_{\mathrm{match}} < 0.07504$).

\begin{proposition}[Matching savings control the median constant]\label{prop:matching}
Put $\overline{C} = \limsup_{n \to \infty} M(n)/n$ over odd $n$.
Unconditionally,
\[
 \overline{C} \le \frac{5}{2} + 5\Delta_{\mathrm{match}}.
\]
In particular, Conjecture~\ref{conj:matching} implies
$M(n) \le \frac{5}{2}n + o(n)$.
\end{proposition}

\begin{proof}
Given $2m$ matched keys, rank $1 \le k \le m$, and a feasible
announcement $r \in \{0, \dots, \lfloor k/2 \rfloor\}$, compare within
each of the $m$ pairs ($m$ comparisons) and put $j = k - r$ (so
$1 \le j \le m$ and $0 \le r \le j$). Exactly $j$ of the $m$ lower
endpoints lie among the $k$ smallest keys. Selecting the $j$th
smallest lower endpoint $p$ (at cost $V_j(m)$) certifies all $j$ of
them. If $r = 0$, then no upper endpoint lies in the $k$ smallest
keys and we return $p$. Otherwise, exactly $r$ partners of those $j$
lower endpoints lie among the $k$ smallest keys; selecting the $r$th
smallest partner $q$ among those $j$ partners (at cost $V_r(j)$) and
returning $\max(p, q)$ (at most one final comparison) solves the
problem. With the convention $V_0(j) = 0$, this gives
$V_k^{\mathrm{match}}(2m) \le m + \max_{0 \le r \le \lfloor k/2 \rfloor}
\bigl(V_{k-r}(m) + V_r(k-r)\bigr) + 1$.

Define $\Phi(n, k) = 2n + \min\{k - 1, n - k\}$ for $1 \le k \le n$,
with $\Phi(j, 0) = 0$. Since $1 \le k \le m$, we have
$\Phi(2m, k) = 4m + k - 1$, while $\Phi(m, j) \le 3m - j$ and
$\Phi(j, r) \le 2j + r - 1$ (also valid at $r = 0$, since
$j = k \ge 1$ gives $0 \le 2j - 1$). Summing yields
\[
 \Phi(m, j) + \Phi(j, r) \le (3m - j) + (2j + r - 1) = \Phi(2m, k) - m.
\]
Put $\rho_* = \limsup_{n \to \infty} \max_{1 \le k \le n} V_k(n)/\Phi(n, k)$,
which is finite by Theorem~\ref{ranks}. By order reversal and padding
with one known maximum (for odd $n = 2m - 1$ and $k \le m$, adding
one known maximum gives $V_k(2m - 1) \le V_k(2m)$ while increasing
$\Phi$ by~$2$), $\rho_*$ can be approached along even sizes $2m$ with
$1 \le k \le m$.

For any fixed $\epsilon > 0$, we have
$V_\ell(n) \le (\rho_* + \epsilon)\Phi(n, \ell) + O_\epsilon(1)$ for
all $n \ge 1$ and $0 \le \ell \le n$. Applying this to both
subproblems and combining with
$V_k(2m) \le V_k^{\mathrm{match}}(2m) + (2\Delta_{\mathrm{match}} + o(1))m$
gives, uniformly for $1 \le k \le m$,
\[
 V_k(2m) \le (\rho_* + \epsilon)\Phi(2m, k)
   - (\rho_* + \epsilon - 1 - 2\Delta_{\mathrm{match}})m + o(m) + O_\epsilon(1).
\]
Since $\Phi(2m, k) \le 5m$, letting $\epsilon \downarrow 0$ yields
\[
 V_k(2m) \le \rho_*\Phi(2m, k)
   - (\rho_* - 1 - 2\Delta_{\mathrm{match}})m + o(m)
\]
uniformly for $1 \le k \le m$. A strictly positive coefficient
$\rho_* - 1 - 2\Delta_{\mathrm{match}}$ would divide through by
$\Phi(2m, k) \le 5m$ to contradict the definition of $\rho_*$. Thus
$\rho_* \le 1 + 2\Delta_{\mathrm{match}}$. Finally, since
$\Phi(2m + 1, m + 1) = 5m + 2 = \frac{5}{2}(2m + 1) - \frac{1}{2}$,
we obtain
$\overline{C} \le \frac{5}{2}\rho_* \le \frac{5}{2} + 5\Delta_{\mathrm{match}}$.
\end{proof}

Taken together, Conjectures~\ref{conj:block} and~\ref{conj:matching}
would imply
$2.320004 < \lim_{n \to \infty,\, n\text{ odd}} M(n)/n
= C_{\mathrm{blk}} \le 2.5$ (though even then the exact limiting
constant need not equal~$2.5$).

\subsection{Computational Verification and Trust Boundary}
Both proofs separate general mathematical reasoning (proved analytically
in the text) from finite case analyses certified by exact arithmetic.
Table~\ref{tab:trust} summarizes this trust boundary. Every acceptance
decision in the ancillary scripts uses only Python standard-library
integers and exact rationals (\file{fractions}); decimal diagnostics
printed in logs are for readability only and do not enter any
acceptance test. For example, with $t = (x - 1)/(x + 1)$, the tail
from $j = m$ of $\ln x = 2\sum_{j \ge 0} t^{2j+1}/(2j + 1)$ has
absolute value at most $2|t|^{2m+1}/((2m + 1)(1 - t^2))$, providing
exact rational enclosures for logarithms.

\begin{table}[!htbp]
\centering
\footnotesize
\caption{Trust boundary between paper proofs and exact-arithmetic
verification scripts in \file{anc/}.}
\label{tab:trust}
\begin{tabularx}{\textwidth}{@{}>{\raggedright\arraybackslash}p{3.2cm}YY@{}}
\toprule
Component & Proved analytically in paper & Certified by exact-arithmetic scripts \\
\midrule
Lower potential \& variations (Section~\ref{lower}) &
Potential definition, terminal $O(\sqrt{n}\ln^2(2n))$ bound, Lemma~\ref{lem:maxlaw}, \eqref{matrix}, Lemmas~\ref{average}--\ref{lem:trial} &
Marginal bands~\eqref{bands} and rational logarithm enclosures (\file{lower/active.py}, \file{lower/interior.py}) \\
Local comparisons \& mergers (Section~\ref{local}, App.~\ref{ordinary}--\ref{merge}) &
Reduction to two-, three-, and four-site tests; cutoff checks; cross-component $O(L_0^{-1})$ bound &
$80$ ordinary cells, $598$ three-site boxes, $48$ four-site boxes, $257$ ordinary and $15$ double-leaf mergers, plus independent audits (\file{lower/active.py}, \file{lower/interior.py}, \file{lower/merger.py}, \file{lower/audit_local.py}, \file{lower/audit_merge.py}) \\
Pending-tree activations (Section~\ref{local}, App.~\ref{activate}) &
Reduction to types M, I, O, F; outside-$[1/2,2]$ bound; free-leaf projection &
All $1{,}293$ contact cases ($6{,}856$ forward Horner and $7{,}222$ reverse binomial positive subintervals; \file{lower/activation.py}, \file{lower/audit_act.py}) \\
Stage value, support \& recursion (Sections~\ref{stage}--\ref{products}) &
Fixed point $\mathcal{W}$, Lemmas~\ref{implement}--\ref{critical}, envelope~\eqref{envelope}, Lemma~\ref{balance}, Prop.~\ref{prop:bellman}, Lemma~\ref{segments} &
Affine identities and six-row envelope (\file{reductions.py}, \file{allocations.py}); $6{,}001$ forest charges and $36{,}470$ charge pairs (\file{returns106/hooks.py}, \file{audit_grid.py}) \\
Finite exclusion of Table~\ref{tab:targets} (Section~\ref{upperend}, App.~\ref{stock}) &
Endpoint continuation, plans $\Plan{B},\Plan{C},\Plan{N},\Plan{A}$, nine-key cap cascade, grouped-return recursion &
Poset embeddings, $S, P, S+P$, forks, quartets, chain envelope, $4$- and $8$-block placements, and $18{,}286$ rooted boxes (\file{interfaces.py}, \file{cone26/orders.py}, \file{small.py}, \file{quartets.py}, \file{forks.py}, \file{frontier.py}, \file{bellman.py}, \file{audit.py}, \file{audit_shape.py}, \file{audit_branches.py}, \file{stockcheck.py}) \\
\bottomrule
\end{tabularx}
\end{table}

\paragraph{Reproducibility.}
To replay all checks from the ancillary directory \file{anc/} on a
Unix-like system with standard Python~3.9 or later (no external
packages or network access required), verify file integrity against
\file{SHA256SUMS} and run \file{python3 -ISB run.py}. The file
\file{README.txt} indexes all seven lower-bound and $35$ upper-bound
checks; a complete run terminates with \file{PASS: 42 finite checks}.
On a single core of an Apple~M4 machine running CPython~3.9.6, the
full verification suite completes in approximately $2.5$ minutes.

\section*{Declaration of AI Assistance}
The main results, proof arguments, computational certificates,
consistency checks, and initial draft of this manuscript were
developed with substantial assistance from OpenAI GPT, and
subsequent stylistic and structural polishing was carried out with
assistance from Google Antigravity. The accompanying scripts verify
the finite exact-arithmetic inequalities. The authors retain full
responsibility for all claims, and have examined the overall
structure, definitions, main theorems, and high-level proof strategy.
Formal verification of these
results in Lean is currently underway and has not yet been completed.
\appendix

\section{Local Tests for the Lower Bound}\label{app:lower}
This appendix details the finite exact-arithmetic tests certifying
Proposition~\ref{step}: interior active--active comparisons
(Appendices~\ref{ordinary}--\ref{four}, verified by
\file{lower/active.py}, \file{lower/interior.py}, and
\file{lower/audit_local.py}), component-merging comparisons
(Appendix~\ref{merge}, verified by \file{lower/merger.py} and
\file{lower/audit_merge.py}), and pending-tree activations near a
special leaf (Appendix~\ref{activate}, verified by
\file{lower/activation.py} and \file{lower/audit_act.py}). Within
each subsection below, auxiliary letters such as $A, B, C, D, H, U, W,
s, h$ are scoped locally to the test being described.

The first three tests rely on a single two-bit identity. After
averaging out free kernels via Lemma~\ref{average}, let $H$ be a
four-entry table ordered as $00, 10, 01, 11$ on bits $(X, Y)$ with
means $(p, q)$. Writing $\B_{p,q}(H)$ for expectation under
independent marginals $(p, q)$ and
$\partial H = H_{00} + H_{11} - H_{10} - H_{01}$ for the alternating
sum, we have
\[
 \E H = \B_{p,q}(H) + \partial H\,\Cov(X, Y),\qquad
 \T(H) = \partial H\,\T(XY).
\]
In the second identity, averaging out free kernels incurs only the
$O(L_0^{-2})$ error of Lemma~\ref{average}. Accordingly, we mix
trials so that $\partial H = 0$ for the trial density $L$ (eliminating
$\T(L)$ up to $O(L_0^{-2})$), while requiring $\partial H \ge 0$ for
the lower score table after deductions (so positive association drops
the covariance term safely). Every trial factor is log-affine on the
selected answer or positive on existing chains, preserving
log-supermodularity, and every factor independent of a retained mark
given the remaining bits preserves its free kernel.

We also use one general covariance estimate for marked sites. For
any $j \ne i$, \eqref{conditional} gives
$C_{ij} = (1 - t_i)C_{lj} + t_i C_{uj}$. By positive association
(Lemma~\ref{lem:maxlaw}(ii)), $t_i(1 - t_i)|C_{uj} - C_{lj}| \le C_{ij}$,
so for every function $a$ of a single bit $X_j$,
\begin{equation}\label{covtest}
 \bigl|t_i(1 - t_i)\E[F_i\,a(X_j)] - V_i\,\E a(X_j)\bigr|
 \le |a(1) - a(0)|\,C_{ij}.
\end{equation}
This inequality remains valid with constant anchors and when
$D_i = 0$.

\subsection{Ordinary Endpoints}\label{ordinary}
By bit reversal and exchange of endpoints, the ordinary weight pairs
to check are $00, 30, 10, 20, 11$, and $21$. The data files specify
mixtures with positive weights $\lambda_j$ and trial densities $L_j$.
Suppressing $j$, put $B = \lambda_j L_j = (a_0, b_0, c_0, d_0)$ with
$a_0, d_0 > 0$ and $b_0 c_0 = 0$; the unmodified mixture obeys
$\sum_j \partial B^j = 0$. Each row also specifies two nonnegative
step sizes $h, k$ shared by all its trials (set the corresponding
step to $0$ whenever that site is unmarked). Define
\[
 U = \frac{h}{a_0}(b_0 - d_0,\, c_0 - a_0),\qquad
 W = \frac{k}{d_0}(c_0 - d_0,\, b_0 - a_0).
\]
On the free event of the first site ($F_1 = 1$), put $s_1 = t_1 U_0$
when $X_1 = 0$ and $s_1 = (1 - t_1)U_1$ when $X_1 = 1$; set $s_1 = 0$
otherwise. Define $s_2$ analogously using $W$, and replace $L_j$ by
$L_j(1 + s_1)(1 + s_2)$. Every entry of $U$ and $W$ strictly exceeds
$-1$, so the extra factors are strictly positive on chain words. We
remove any marks on the two queried sites; neither site can be an
anchor of the other because they were incomparable.

Direct multiplication gives, for each $y \in \{0,1\}$ and each
$x \in \{0,1\}$,
\[
 \sum_x B_{xy} U_x = -h d_0,\qquad
 \sum_y B_{xy} W_y = -k a_0,\qquad
 \sum_{x,y} B_{xy} U_x W_y = hk\,\partial B.
\]
Averaging over the first free kernel changes the linear term by
$-h d_0 t_1(1 - t_1)F_1$ and similarly at the second site. The
product term cancels across the mixture because
$\sum_j \partial B^j = 0$, and the sum of base densities is affine.
Lemma~\ref{average} therefore ensures that the total $\T(L)$ residual
is $O(L_0^{-2})$, even when anchors are shared.

Set $D = B\ln(\omega/L_j)$ entrywise (taking $0$ on forbidden
entries). With $R_1(s) = (1 + s)\ln(1 + s) - s$, define
$\phi(s) = s^2/2$ for $s \ge 0$ and $\phi(s) = R_1(s)$ for $s < 0$.
Integrating $R_1''(s) = 1/(1 + s)$ twice shows that
$R_1(ts) \le t^2\phi(s)$ for all $0 \le t \le 1$. Before subtracting
the removed mark bonuses, the modified entropy score is the
expectation of
\[
 B + D + D(s_1 + s_2) + (D - B)s_1 s_2
 - B\bigl[(1 + s_2)R_1(s_1) + (1 + s_1)R_1(s_2)\bigr].
\]
The $-B s_1 s_2$ term cancels in the mixture. Conditioning on all
coordinates except the second gives $\E[B s_2 \mid X_{-2}] \le 0$ by
the second identity above, so dropping the cross deductions
$-B s_2 R_1(s_1)$ and $-B s_2(1 + s_1)G_1$ can only lower the
expected score; the same holds with the two sites exchanged.

Let $C$ be an entrywise lower table for $\sum_j(B^j + D^j)$. For the
first site, form lower bounds on
\[
 A^{(1)}_{my} = \sum_j\left[
  \sum_x D^j_{xy} U^j_x
  - B^j_{my}\bigl\{\phi(U^j_m) + \eta(1 + \max(0, U^j_m))\bigr\}
 \right],
\]
and transpose using $W$ for the second site. Indeed, on the free
event the linear term contributes $t(1 - t)\sum_x D_{xy} U_x$ after
averaging, and the two remainders are bounded by $t(1 - t)$ times the
displayed deductions with row weights $t, 1 - t$ (since $G_1$ takes
values $\eta t^2$ and $\eta(1 - t)^2$ on free cells). Let $\alpha_i$
be the minimum row expectation evaluated at the other site's mean
over the cell, and let $\beta_i$ be the largest absolute difference
within a row. By~\eqref{covtest}, the contribution is at least
$V_i\alpha_i - \beta_i C_*$, where $C_*$ is the covariance of the two
queried bits. Choosing $w_* \le \min(0, \sum_{j,x,y} D^j_{xy} U^j_x W^j_y)$,
the remaining mixed term is at least $w_*(V_1 + V_2)/8$, because the
product of the two free variances averages to at most
$\min(V_1, V_2)/4$. Sufficient strict inequalities are therefore
\[
 \partial C \ge \sum_i \beta_i,\qquad
 \B_{p,q}(C) + \tfrac{1}{4}\sum_i \min(0, \alpha_i + w_*/8) > \rho.
\]
Omitting an absent mark only improves this bound. The tables
\file{lower/unmarked.txt} ($14$ cells for classes $00, 30$) and
\file{lower/ordinary.txt} ($66$ cells for the remaining four classes)
supply the rows. Rectangular and triangular subdivisions cover the
bands~\eqref{bands} intersected with $[0.21, 0.79]$. On each
triangle, writing the quadratic form in barycentric coordinates,
nonnegative coefficients on all vertex pairs certify nonnegativity
and strictly positive coefficients certify strictness.

\subsection{One Parent and Two Endpoints}\label{three}
Reflect if needed so that $y < x$ is a low special leaf of weight~$4$,
and let $z$ be the other queried endpoint. Label the case by the
weight pair $(j, k)$, where $j$ is the weight of $z$ and $k$ is the
weight of $x$. When both endpoints are low special leaves, choose $x$
to have weight different from~$3$ whenever possible; the remaining
case $43$ is handled in Appendix~\ref{four}. Index the six legal
words $000, 001, 100, 101, 110, 111$ on $(x, y, z)$ from $0$ to $5$.
For any six-entry table $H$, put $s = p_y$, $p = p_x$, $q = p_z$, and
\[
 M_i(H) = (1 - p)H_i + (p - s)H_{2+i} + s H_{4+i},\qquad
 D_i(H) = (p - s)H_{2+i} + s H_{4+i} - p H_i\qquad (i = 0, 1).
\]
Conditioning the leaf $y$ on its parent $x$ yields
\[
 \E H = (1 - q)M_0(H) + q M_1(H)
        + \frac{C_{xz}}{p}\bigl(D_1(H) - D_0(H)\bigr),
\]
and for $\T(H)$ only the last term remains with $T_{xz}$ in place of
$C_{xz}$, up to the $O(L_0^{-2})$ error of Lemma~\ref{average}. Here
$p \ge s \ge 0.188$. The trial density templates have the form
$(u, 0, v, 0, w, z')$ or $(u, v, uw, vw, 0, z')$ with positive
parameters, each log-affine on the chosen order. We mix two tables
with opposite signs of $D_1(L) - D_0(L)$ to cancel that difference,
require the corresponding difference for a lower table of $C(L)$ to
be nonnegative after mixing, and require the independent part less
deductions to exceed $\rho$. Any marks on $x$ or $z$ are removed at
cost at most $\eta\max L / 4$ each.

In class~$13$, the parent $x$ carries weight~$3$ and is therefore
unmarked, so we replace the coarse mark deduction on $z$ by a finer
one. If $z$ is marked, apply the multipliers of
Appendix~\ref{ordinary} on its free event using
$U = h(D_1(L), -D_0(L))$. Because $y$ is a leaf, neither anchor of
$z$ can be $y$. Averaging first over $z$ and then over $y$ adds
$t_z(1 - t_z)F_z$ times a function of $X_x$ whose difference equals
$\sum_i U_i D_i(L)/p = 0$. The added term is thus affine after
averaging, even if $x$ is an anchor of $z$.

To form conservative explicit deductions, put $H = C - L$ (where $C$
is the lower score table) and enclose each $U_i$ in an interval
$[a_i, b_i]$ with $a_i > -1$ on each $(s, p)$ box. Set
\begin{align*}
 K_i &= \frac{\max(a_i^2, b_i^2)}{2\min(1, 1 + a_i)}
        + \eta\bigl(1 + \max(0, b_i)\bigr),\\
 m_i &= M_i(L)K_i - \sum_j \min\bigl(a_j M_j(H),\, b_j M_j(H)\bigr),
\end{align*}
and deduct from the independent term and the covariance coefficient,
respectively,
\begin{align*}
 &\max\!\left(0,\, \max_{0 \le t \le 1} t(1 - t)\bigl[t m_0 + (1 - t)m_1\bigr]\right),\\
 &\max_i\bigl\{|D_i(L)| K_i\bigr\}
  + \sum_i \max(|a_i|, |b_i|)\,|D_i(H)|.
\end{align*}
To check validity, for any increment $v$ we have
$C_{\mathrm{ex}}(L(1 + v)) \ge C + vH - L R_1(v)$ (where
$C_{\mathrm{ex}}$ denotes the exact score); combining the integral
remainder bound on $[a_i, b_i]$ with the removed mark cost produces
$K_i$. Averaging on the free event yields the first deduction as in
Appendix~\ref{ordinary}, while replacing the conditional parent mean
by $p$ costs at most $C_{xz}/p$ times the second deduction
by~\eqref{covtest}, since the parent difference is $D_i(H)/p$. For
fixed box constants, both deductions are convex in $(s, p)$. Writing
$(s, p) = \sum_v \lambda_v v$ as a convex combination of the four box
corners, bounding each deduction $d$ above by $\sum_v \lambda_v d(v)$,
and clearing the positive slope difference in the mixture produces a
homogeneous quadratic in $\lambda_v$, verified by polarization at
both endpoints of the affine variable $q$. The cubic maximum over
$t \in [0,1]$ is bounded using Bernstein upper coefficients on
subintervals. The subdivision tree in \file{lower/three.txt} uses
\texttt{S}, \texttt{Q}, \texttt{P} to bisect $s, q, p$; empty cells
are justified by $s_{\min} > p_{\max}$.

\subsection{Two Low Leaves with Extreme Parents}\label{four}
Consider two low special leaves $y < x$ and $z < w$ whose parents $x$
and $w$ both carry weight~$3$ (and are therefore unmarked), with
$p = p_x \ge q = p_w$. Put $h = (p + q)/2$ and
$t = (p_y + p_z)/(p + q)$; by~\eqref{bands} and the $0.812$ majority
cutoff of Section~\ref{local} (which forces $p_y, p_z > 0.188$, as in
Appendix~\ref{three}), we have
$0.666 \le h \le 1$, $0.188 \le t \le 0.552$, and
$0.188 \le ht \le 0.367$. Whenever a parent bit equals~$1$, its leaf
is free, and its conditional parameter $\theta = p_y/p$ lies in the
same interval. By Lemma~\ref{free} and~\eqref{matrix}, the two free
parameters differ from the same reference probability---and hence
from their weighted average $t$---by $O(L_0^{-1})$. Moreover, the
leaves are conditionally independent given the parents, even when
$x = w$.

We answer $y > z$. On $(x, w, y, z)$, order the seven legal
configurations as $0000$, $1000$, $0100$, $1100$, $1010$, $1110$,
$1111$ and
assign trial densities $(A, Au, Av, Auv, B, Bv, D)$, keeping the
first parent $x$ at weight~$3$. When $x = w$, we evaluate only the
consistent cells; because the first parent's weight ratio is~$1$, the
parent weight change is counted once. Whenever $y$ switches to
weight~$1$ or~$2$, we mark $y$ on $z < y < x$. On the free event
$X_x = 1, X_z = 0$, its conditional odds are multiplied by $B/(Au)$.
Over a $t$-interval $[l, r']$, we add to score entries $1, 3, 4, 5$
(zero-based) the bonus
\[
 L_j\,\eta\min_{\xi \in \{l, r'\}}
 \frac{(1 - \xi)Au\,\xi B}{\bigl((1 - \xi)Au + \xi B\bigr)^2}.
\]
The minimum is attained at an endpoint by monotonicity of the updated
mean and concavity of its variance, and uniform continuity of the
finitely many formulas absorbs the $O(L_0^{-1})$ difference between
the true leaf parameters and $t$, including at box boundaries.

Averaging out both leaves at the common parameter $t$ yields a
four-entry parent table. Mixing two trials to cancel the alternating
sum of the density produces a mixed lower score table $c$, for which
we check
\[
 \Delta = \partial c \ge 0,\qquad
 2(c_{10} - c_{01}) \ge 0.334\,\Delta,\qquad \B_{h,h}(c) > \rho.
\]
Indeed, moving from $(h, h)$ to independent means $(p, q)$ changes
the expectation by $s'(c_{10} - c_{01}) - (s')^2\Delta$, where
$s' = (p - q)/2 \le 0.167$. Positive association and boundedness of
$T_{xw}$ absorb the remaining error. The file \file{lower/four.txt}
subdivides $(h, t)$; after clearing the positive mixture denominator,
the tests have degrees at most~$2$ and~$4$, respectively.

\subsection{Merging Active Components}\label{merge}
For a proposed comparison answer between two distinct active
components, take $L$ equal to the answer indicator multiplied by the
unary weight ratio, so that $C(L) = L$. Except when both endpoints are
equally oriented special leaves, we try all ordinary weight changes
on the two endpoints. Removing a mark on one endpoint costs at most
$\eta\max L / 4$, or---after averaging over the other component to
obtain conditional factors $u, v$ for the two values of the marked
bit---at most
\[
 \eta\max_{0 \le t \le 1} t(1 - t)\bigl[tu + (1 - t)v\bigr]
 \le \eta\left(\frac{u + v}{8} + \frac{(u - v)^2}{32(u + v)}\right),
\]
taking $0$ when $u + v = 0$. (Writing $t = 1/2 + x$, bounding the odd
term by $|x|\,|u - v|/4$, and maximizing the resulting quadratic
verifies this upper bound.) Because the right-hand side is convex in
the other endpoint's mean, checking rectangle corners after
subdivision suffices.

For two low special leaves $y < x$ and $z < w$ in distinct
components, put $s = p_y \ge q = p_z$ and $p = p_x$, and define
\[
 H_{u,v} = (1 - q)\bigl((1 - s)u + sv/e_*\bigr) + qsvr/e_*^2.
\]
Answering $y > z$, switching $z$ to weight~$0$, and giving $y$
weights $(u, v)$ while leaving both parents unchanged yields total
mass $H_{u,v}$ by component independence. We use $(u, v) = (1, r)$
for $s \le 0.270$, and $(a, d)$ for $s \ge 0.327$ or for
$q \le s - 0.0025$ in the intermediate band. On the remaining narrow
strip, the rule depends on the weight of the parent $x$:
\begin{itemize}
 \item For parent weight changes $0 \to 1$ or $2 \to 3$ with ratios
   $(g, f)$ (where $f > g$), replace $1 - s$ in $H_{a,d}$ by
   $(1 - p)g + (p - s)f$ and multiply the two $s$-terms by $f$,
   substituting $p \ge s$ or $p \ge 0.503$, respectively; in the
   $2 \to 3$ case subtract $\eta/2$.
 \item For $1 \to 0$, answer $y < z$ and switch $y, z$ to weights
   $0, 1$, using $p = 0.497$, $g = 1/a$, and $f = r/d$ in the lower
   bound
   \[
    \bigl[(1 - q)a + qd/e_*\bigr]\bigl[(1 - p)g + (p - s)f\bigr]
    + qsfdr/e_*^2 - \eta/2.
   \]
   Both $\eta/2$ deductions follow from $\max L \le 2$ (so removing a
   possible parent mark costs at most $\eta\max L / 4 \le \eta/2$).
 \item For weight~$3$, keep the parent unchanged and mark $y$, adding
   to $H_{a,d}$ the mark bonus $\eta(1 - q)BC/(B + C)$, where
   $B = (0.666 - s)a$ and $C = sd/e_*$ (monotonicity in $p \ge 0.666$
   justifies replacing $p$ by $0.666$).
\end{itemize}
Unchanged parent marks retain their free parameters because the
trial does not tilt those parents. After factoring $1 - q$ out of the
bonus, the mass is affine in $q$. At both $q$-endpoints, clearing
positive denominators reduces each test to polynomial sign checks,
verified by \file{lower/merger.py} and \file{lower/audit_merge.py}.

\subsection{Activation near a Special Leaf}\label{activate}
In activation type~F, a low special leaf $y < x$ meets the lower end
of an arriving pending pair $z < w$ (or all orders are reversed). By
Lemma~\ref{free}, conditioned on $X_x = 1$ the reference odds of $y$
are $e_* u^2$, and projection replaces the true conditional
probabilities by projected ones up to an $O(L_0^{-1})$ error weighted
by $p_x$. Each projected probability is at least $\exp(-\eta)$ times
its reference value if $x$ is eligible for marking, and equals it
otherwise; removing a possible mark on $x$ costs at most $\eta$ times
the mass in~\eqref{criterion}. Hence $c = 1 - 2\eta$ suffices when
$x$ can be marked, and $c = 1$ otherwise. In the marked type-F trials
the parent $x$ has weight~$3$: for $y < z$ we mark $z$ (free when
$X_y = 0, X_w = 1$), and for $z < y$ we mark $y$ (free when
$X_z = 0, X_x = 1$). In the latter case, the reference odds cancel
the old leaf weight denominator, restoring the standard odds
$u^2 w(1)/w(0)$. Conditional free masses $v_0, v_1$ contribute the
unnormalized bonus $\eta v_0 v_1/(v_0 + v_1)$ (continuous at $0$),
giving the same free-variance calculation as in type~O at the
reference odds, with the weighted projection error absorbed by strict
slack.

For every activation trial, we enumerate all legal extensions with
the appropriate conditional old weight denominators and multiply by
$u^s$ to clear negative powers of $u$. On a closed interval
$[l, h]$ of the tilt parameter $u$, substituting $u = (l + ht)/(1 + t)$
for $t \ge 0$ and clearing the remaining positive powers of $1 + t$
yields a polynomial in $t$; strictly positive coefficients (including
both endpoints) certify strict positivity across the entire interval.
In \file{lower/activation.txt}, a star (\texttt{*}) bisects an
interval of the tilt parameter $u$, a plus sign (\texttt{+}) selects
marks, and a colon (\texttt{:}) joins trials with a specified
rational mixture. The forward verifier \file{lower/activation.py}
evaluates the polynomials by Horner's rule, while the reverse
verifier \file{lower/audit_act.py} sums conditioned subtrees under
reversed edges using the binomial theorem; reflected trials invoke
the target row at $1/u$, including its test for marks. Together, the
eight pending tree types generate $939$ type-M, $256$ type-O, $8$
type-F, and $72$ necessary type-I cases. The verification covers
$1{,}293$ cases in total, including $18$ additional internal pairs
already ordered by transitivity (implied comparisons require no
activation); nine cases use reflection.

\section{The Finite Exclusion Certificate}\label{stock}
This appendix details the finite exclusions completing the proof of
Theorem~\ref{ranks}: forks and double arms (Appendix~\ref{app:small},
\file{small.py}), quartets and joint fork prices (Appendix~\ref{app:quartets},
\file{quartets.py} and \file{forks.py}), chains, pairs, and $P + S$
(Appendix~\ref{frontier}, \file{frontier.py} and \file{bellman.py}),
and the remaining rooted orders ($21$ cases in \file{stockcheck.py},
Appendix~\ref{rooted}, together with \file{audit.py}). Throughout, costs are
rounded upward and savings downward. By concavity, any test using the
binary-product operator $F$ on separately affine inputs reduces to
the corners of a parameter box; for the forest-improved operator
$\FF$---which is a supremum and need not be concave---we rely solely
on monotonicity or the Segment Test (Lemma~\ref{segments}).

\subsection{Forks and the Five-Key Double Arm}\label{app:small}
First suppose $s(E_*) = 3.96$ for the five-key double arm
$E_* = \{0 < 1 < 2,\, 0 < 3 < 4\}$, working in its minimum-root
orientation. On $[0.355, 0.383]$, test~$2$, and if~$2$ is high
test~$4$: a low first answer assigns $0, 1, 2$ below and leaves
$3, 4$ free; if only~$4$ is low, assign $0, 3, 4$ below and~$2$
above, leaving~$1$ free; if both are high, test~$1$ and~$3$, leaving
$0$ free when all four are high. On $[0.383, 0.705]$, test~$1$, and
if~$1$ is low test~$3$: if~$1$ is high leave $0, 3, 4$ free; if only
$3$ is high leave~$2$ free; if both are low test~$2$ and~$4$. These
tests establish endpoints $(0.705, 0.645)$. For $x \le 1.28$, extend
the first endpoint to $u_0(x)$ via the pair flow~\eqref{flow}.
Selecting site~$1$ as representative then yields the contradiction
\[
 F\bigl(2l + x + (x - 1)/2,\ 2h + \max(Y_0, J_0 - x)\bigr) > 3.96.
\]
We evaluate this at the knots $x \in \{q, J_0 - Y_0, 1.28\}$ and
check the tail $x \ge 1.28$ without the pair flow.

For an individual fork $W$, let $g$ be its target ($1.65$ or $1.63$)
and let $K$ be the target of $W + mP$ in the same frame. Equality
$s(W) = g$ implies $x \ge (K - g)/m$, while comparing the two leaves
of $W$ forces $y \le 1 + g$. Apply the middle test $M(p)$ in both
orientations up to $0.65$ for $W^+$ and $0.661$ for $W^-$. In the
local frame, compare the roots of two forks and test the larger root:
if high, assign its fork above and leave the other fork free;
otherwise both roots are low, so in each fork compare the two leaves
and test the smaller leaf. A high answer yields an upper pair, while
after a low answer we pool the remaining tips via~\eqref{tips} at
$(r, k) = (2, 4)$ with $b = (q, g, 2.93, 3.96, 5.572)$, giving
\[
 \LL(2 + j, b_j) + (4 - j)C_p/2 - (4 + j) > 2 + 2g.
\]
Here three low leaves form a double arm $E_*$ or $L$, and four low
leaves form $R$. In the reverse orientation, test both leaves and
leave the root free when both are low. This advances both endpoints
to $0.713$. Selecting a leaf as representative then gives
$F(2l + (x - 1)/2,\, h + x) > g$ at the minimum allowed $x$, and
hence throughout. The script \file{small.py} verifies both
exclusions.

\subsection{Quartets and Joint Fork Prices}\label{app:quartets}
Equality on $Q$ or $Q + 0.7P$ forces $m = s(Q) = \max(2.93, G - 0.7x)$,
with $G = 3.865$ in the positive frame and $G = 3.853$ in the
negative frame. Write $Q$ as $a < b,\, a < c < d$. For small $p$,
test the short leaf $b$: a high $b$ leaves the three-chain $a < c < d$
free, giving $E_p + Y_0 - 1$. Otherwise test $d$: two lows give the
first row of Table~\ref{tab:quartet-flow}, whereas a high $d$ starts
the reflected pair procedure of~\cite{dzupper} on $c < d$, carrying
$a, b$ below the center and stopping at size four. In the six-low
outcome (say $c_1 < c_2$), we retain $a_1 < b_1$, $a_1 < c_1 < c_2$,
and $a_2 < b_2$; in the ten-low outcome, the two surviving $c$'s give
the same quartet while leaving three pairs; and if the larger
surviving $c$ is high, we emit its two-copy group at cost $6 + 2$ and
retain the other group with its six tests already paid.

\begin{table}[!htbp]
\centering
\small
\caption{Outcomes of the reflected pair procedure on $Q$ (carrying
$a, b$ below the center and stopping at four copies).}
\label{tab:quartet-flow}
\begin{tabular}{rrrll}
\toprule
Copies & Tests & Lower count & Lower return & Upper return \\
\midrule
$1$ & $2$ & $4$ & $Q$ & empty \\
$2$ & $6$ & $6$ & $Q + P$ & $2S$ \\
$4$ & $14$ & $10$ & $Q + 3P$ & $2P + 2S$ \\
$2$ & $8$ & $4$ & $2P$ & $Q$ \\
\bottomrule
\end{tabular}
\end{table}

Apply this procedure on $[p_0, p_1]$ whenever $p_0 < p_1$. From $p_1$
to $u_1$, test $c$, then $b$ and $d$ if $c$ is low, leaving $a, b$
free if $c$ is high. This establishes the reverse bound $1 - p_0$.
For $x \le x_*$ (with $x_* = 1.310$ or $1.295$ in the two frames),
extend the reverse bound to the reverse $u_0(x)$ via~\eqref{flow},
and substitute that bound into $h$.

Next advance to $u_2$ by selecting $b$ as representative when $c$ is
high: taking $a, b$ leaves $c, d$ above the center, while taking $b$
alone leaves a test of $a$. At a first hard weight $p \in [u_1, u_2]$
with $l = pA + (1 - p)r^-_1$, we check
\[
 F\bigl(2l + C_p,\ h + \min(L_p + C_p,\, 3(1 - p)D + pY_0) - 1\bigr) > 1 + m.
\]
For $x \le x_*$, use~\eqref{flow} from $u_2$ to the local $u_0(x)$,
then apply Plan~$\Plan{A}$ in reverse directly on the existing
quartet (at cost $1 + m$) to reach $0.81$ for $x \le x_*$ and $0.80$
otherwise. Close with $F(2l + x,\, h + \max(Y_0, J_0 - x)) > m$. The
script \file{quartets.py} interpolates $p_0, p_1, u_1, u_2$ on
$[q, 1.18]$ and $[1.18, x_*]$ (including the bend $J_0 - Y_0 = 1.1425$),
and freezes the endpoints at the separate choice for $x_*$ on the
final ray $x \ge x_*$, since $m$ can only decrease there.

\paragraph{Joint fork prices.}
For equality on $W + mP$, put $g = K - mx$. The individual fork
bounds force $x \le 1.285$ for $W^+$ and $x \le 1.270$ for $W^-$. We
again have $y \le 1 + g$, open with the middle test $M(p)$ followed
by~\eqref{flow}, and test both leaves in the reverse orientation. In
the local frame, compare corresponding leaves of two forks
$r < a,\, r < b$ and $t < c,\, t < d$; if $a < c$, retaining the free
pair $t < d$ bounds the quartet $r, a, b, c$ by $1 + 2g - x$. We
establish the reverse bound first, and bridge the gap between $M(p)$
and~\eqref{flow} by testing $a$ in this quartet (if low, test $b, c$;
if high, select $b$).

To close, test the leaf representative $\FF(2l + \sigma,\, h + x) > g$.
For $x \ge 1.12$, even $F$ suffices. Below $1.12$, define the linear
threshold $\theta = 0.0847 - 0.8(x - q)$ for $W^+$ and
$\theta = 0.083 - 0.8(x - q)$ for $W^-$. On the trapezoid
$1.133014 - x \le \sigma \le \theta$, apply Plan~$\Plan{B}$ in the
positive frame (and afterwards in the negative frame for $W^-$),
stopping each step at the zero of its strictly decreasing second
surplus. Both resulting endpoints are affine in $(x, \sigma)$, so we
apply Lemma~\ref{segments} to all vertex pairs of the trapezoid. For
$\sigma \ge \theta$, the leaf test at $\sigma = \theta$ already
closes every case except $W^-$ with $x \le 1.099$.

In that remaining case, take two copies $a, c < d$ and $e, f < g'$ in
positive coordinates, compare $a$ with $e$, and name the copies so
that $a < e$. Write $M = s(Q^-)$. Selecting $c$, and then $d$ on its
lower branch, yields
\[
 1 + 2g \ge \FF\bigl(l + F(2l + g,\, h + M),\ 2h + M\bigr).
\]
Indeed, taking $c, d$ leaves the quartet $a < e < g',\, f < g'$,
whereas taking $c$ alone leaves a choice of $a, d$ or $d$ with a fork
or this quartet remaining. If $v \ge 0.794$, the leaf test closes at
$0.794$. Otherwise, apply Plan~$\Plan{A}$ on the existing quartet at
the hard $v$ to bound $M$ from below by its smaller branch value
minus~$1$, replacing $\FF, j(i), \sigma$ with $F, J_0 - i, \theta$
and fixing the child bounds at the opening. Minimizing over the
endpoints of $[u_0(x), 0.794]$ and $[Y_0, J_0 - q]$ produces concave
estimates of $M$ and of the inner $F$ in $x$, so their endpoint
chords suffice for the outer test. In fact, the grid entry
$H_{259} = 2.3597424$ supplies the single charge pair
$((H_{259} + 1)/2,\, H_{259} + 1.259) = (1.6798712, 3.6187424)$
covering the entire outer segment. The script \file{forks.py} checks
all segments and the opening at four knots per frame.

\subsection{Chains and Pairs}\label{frontier}
If any of $I$, $I + P$, $I + 4P$, or $5I + 4P$ attains equality in
Table~\ref{tab:targets}, all four lower bounds on $y = s(I)$ hold and
one is tight, giving
\begin{equation}\label{chainprice}
 y = \max\bigl\{7.010 - 4x,\ 3.7265 - x,\ (17.498 - 4x)/5,\ 2.584\bigr\},
\end{equation}
with bends at $\alpha = 1.0945$, $\beta = 1.1345$, and
$\gamma = 1.1445$. Recall $q = 1.0825$ and $z_0 = 0.04480$. Up to
$\gamma$, open with $M(p)$ from $1/2$ to $0.63$ in both frames; from
$\gamma$ onward, use $M(p)$ to $(0.667, 0.679)$ and~\eqref{tips} to
$(0.679, 0.6886)$. For $x \le 1.294$, continue to $u_0(x)$ in each
frame via~\eqref{flow}. Table~\ref{tab:frontier-steps} lists the
remaining exclusion steps on each $x$-interval, where a superscript
sign restricts a step to one frame and subscripts on $\Plan{N}$
specify $m$.

\begin{table}[!htbp]
\centering
\small
\caption{Exclusion schedule along the chain envelope~\eqref{chainprice}.}
\label{tab:frontier-steps}
\begin{tabular}{lll}
\toprule
Range of $x$ & Representative steps & Closing test \\
\midrule
$[q, \alpha]$ & optional $\Plan{B}^+$, $\Plan{C}$, $\Plan{A}$ & \eqref{twins} \\
$[\alpha, 1.106]$ & $\Plan{C}$, optional $\Plan{A}^-$ & \eqref{twins} \\
$[1.106, \gamma]$ & optional $\Plan{N}_4$ and $\Plan{C}^+$, $\Plan{C}$ & \eqref{twins} \\
$[\gamma, 1.17]$ & $\Plan{N}_1$, $\Plan{C}$ & \eqref{twins} \\
$[1.17, 1.294]$ & $\Plan{N}_1$, $\Plan{N}_0$ & $F(2l, 2h) + s_0 > y$ \\
$[1.294, \infty)$ & $\Plan{N}_0$ & $F(2l, 2h) + s_0 > y$ \\
\bottomrule
\end{tabular}
\end{table}

In the first row, put $s_0 = z_0$; for $x \le 1.088$, first apply
Plan~$\Plan{B}$ up to $0.7915$ if $\sigma \le 0.079$, and otherwise
set $s_0 = 0.079$. In all subsequent rows, set $s_0 = (x - 1)/2$
(frozen at $0.147$ on the ray $x \ge 1.294$, where the plans no
longer depend on $x$). The final two rows close using the middle
representative of $I$.

The script \file{frontier.py} specifies the target endpoints at every
division point. In the third row, for $x \ge 1.1259$, $\Plan{N}_4$
adds $0.14(x - 1.1259)$ to both endpoints; next, for $x \ge 1.11$,
$\Plan{C}^+$ adds $0.003$ to the first endpoint. We interpolate the
endpoints linearly in $x$ and traverse each step along a straight
segment, applying~\eqref{caps} from the second cap onward with
$i = y$ and interpolating the proposed caps $m, t_9$ linearly. For
every test using $F$, all elementary inputs are separately affine in
$x$, the path parameter, and each linear piece of the row mixture, so
concavity and monotonicity reduce the check to corners.

For the first branch of $\Plan{B}$ and the second branch of
$\Plan{C}$, we evaluate at the start of the step; $\Plan{B}$'s second
branch is smallest at the end. Moving the cost inside every $\FF$ by
diagonal translation turns, for instance, the second test of
$\Plan{C}$ into
\[
 \FF\bigl(l_3 - 1 - y,\ \FF(h + 2l - 1 - y,\, h + h_3 + s_0 - 2 - x - y)\bigr) > 0.
\]
We evaluate each elementary argument at its own minimum over the
corners, doing the same for the first test of $\Plan{N}_4$ across the
entire step.

In the second row, $\Plan{C}$ reaches $(0.8021, 0.8061)$. Put
$d = \min(x, 1.1035)$ and advance the second endpoint by
$0.44(1.1035 - d)$ using Plan~$\Plan{A}$. Its low branch is weakest
at the start, while its high branch applies Lemma~\ref{segments} to
the four corners in $(x, i)$ on each linear piece of~\eqref{envelope}
up to $x = 1.1035$. We then close via Section~\ref{finish} with
triple cap $i = J_0 - d$ and $s_0 = (d - 1)/2$, linearly
interpolating $m, t_9$ and lower bounds on $b_0, b_1$ between the two
rows recorded in \file{frontier.py}; the two remaining caps
in~\eqref{caps} and three tests in~\eqref{twins} require only five
segments.

\paragraph{Excluding $P$ and $P + S$.}
For equality on $P$, open as in Section~\ref{lastsingle} up to
$u_0(q)$ in each frame. In the positive frame, apply Plan~$\Plan{B}$
to $0.791$ if $\sigma \le 0.08$ (else Plan~$\Plan{A}$), then advance
by Plan~$\Plan{A}$ to $0.801$. In the reverse frame, apply
Plan~$\Plan{B}$ to $0.804 - \sigma/10$ for $\sigma \le 0.092$ (the
$\Plan{B}$ inequalities and the following low $\Plan{A}$ test are
concave in $\sigma$ on this interval); for $\sigma > 0.092$, use the
first cap of~\eqref{caps} at $2.72916$ and Plan~$\Plan{C}$ to
$0.7943$. Next apply Plan~$\Plan{A}$ to $0.805$ in reverse, follow
the common path to $(v_*, w_*)$, and close by~\eqref{caps}
and~\eqref{twins} at $(2.654, 5.278, 10.505)$.

For equality on $P + S$, we have $\sigma = 1.133014 - x$ with
$1.0825 \le x \le 1.088214$. Reuse the singleton path of
Section~\ref{lastsingle} with $d_0 = 1 + 2z_0 = 1.08960$: because
$\sigma - z_0 \le d_0 - x$, only the first outcome of Plan~$\Plan{B}$
needs a separate check at $\sigma = 0.050514$. Put $b = 2(d_0 - x)$.
The first cap of~\eqref{caps} forces $i' < i - b$ (the two arguments
drop by $b/2$ and $b$ while the cost drops by $b$). Substituting
$(i - b,\, m - 2.2b,\, t_9 - 2.2^2 b)$ and
$S_1 = 1.133014 - d_0 + b/2$ into the remaining tests yields affine
net arguments in $b$; \file{bellman.py} covers the four resulting
segments.

\subsection{Rooted Orders and Tournament Returns}\label{rooted}
The remaining rooted entries of Table~\ref{tab:targets} are excluded
by $21$ invocations of \file{stockcheck.py} (testing the self-dual
order $J$ in both frames) using boxes in $(x - 1, v, w)$. Each
listed order of size $n_0$ and target $\tau$ contains
$\lfloor n_0/2\rfloor$ disjoint pairs, so
$q \le x \le \tau / \lfloor n_0/2\rfloor$ (for $V^+$, splitting gives
$s(C^+) \le 26.73$). Initialize $v, w$ in $[1/2, 1]$ and round
outwards in units of $10^{-7}$. On each box, apply the propagation
rules below twice; close the box if a hard endpoint is impossible, an
upper bound fails, or the target $\tau$ is strictly exceeded.
Otherwise bisect the first coordinate achieving
$\max(2\Delta x, \Delta v, \Delta w)$ in terms of box widths, with
both children including the lower integer midpoint. All $18{,}286$
terminal boxes close within depth~$34$.

\paragraph{Initial inequalities.}
Initialize savings from Table~\ref{tab:targets}, using the right-hand
side of~\eqref{chainprice} for $I$, $\max(2.93, G - 0.7x)$ for $Q$,
$\max(g, K - mx, y - 1)$ for $W$ (where $g$ is the individual fork
target), and $\max(z_0, (x - 1)/2)$ for $S$. Splitting a tree adds
the bounds on its pieces (for example, $s(R) \ge s(J) + x$ via a
crossing four-chain and a pair). Conversely, a lower bound $b$
obtained after comparing corresponding sites of two copies yields
$(b - 1)/2$ per copy. Reject any box with $s(P) > x$, $2s(S) > x$, or
$s(Q) > 1 + 2x$.

Deleting one edge from the auxiliary trees coded \file{H}, \file{K},
\file{G}, \file{Z} in the scripts leaves $Q + P$, $2\texttt{H}$,
$T + \texttt{H}$, and $2W$, certifying bounds $3.95, 7.9, 9.75$, and
$3.16$, respectively. Within a single arm, greedily match unused
pairs first to quartets, then to triples, and then to singletons,
adding $0.16525$, $0.06000$, and $0.005714$ above their separate
return prices (for instance, $3.853 + 0.3q - 2.93 - q = 0.16525$ by
grouping ten copies at a common center with $O(1)$ leftover loss).

\paragraph{Propagation.}
Whenever a hard endpoint is bounded away from~$1$, apply~\eqref{flow}
and Proposition~\ref{prop:bellman}. Testing a key against the center
adds a downset to the low mask or an upset to the high mask; take the
minimum leaf value over the endpoint weight interval and enumerate
disjoint embeddings in the transitive closure. Because the minimum of
affine outcomes of a fixed policy is concave, evaluating at the two
endpoints of the weight interval suffices. The prefix trees in
\file{queue/policies.tsv} also compare within groups of two or four.
We mark a lower return only at its original root; these marks are
local to the tournament and earn no additional credit
from~\eqref{envelope}. For two items with marked and unmarked minimum
values $b, a$, merging two marks for a bonus $\Delta$ yields
$\min(2a, a + b, 2b + (1 - p)\Delta)$. Among four items, three marks
force a sibling pair and four marks allow either two pairs or one
larger tournament; mixed singletons and pairs form a fork or a chain.

A representative takes itself together with some ancestors on one
side, or a subtree rooted at itself on the other, keeping transitive
relations in each residue and using the lower endpoints in
Proposition~\ref{prop:bellman}. The scripts \file{cone26/orders.py} and
\file{cone28/cert.py} reconstruct the cuts and residues of $25$ basic
and $88$ selected rules together with the masks in
\file{cone28/cuts.txt}. Note that two positive $32$-key groups earn
$26.73$ each only when joined by the next comparison; an isolated
positive $32$-key group earns $26.68$.

\paragraph{One recursion for grouped returns.}
In a tournament of $2^h$ blocks, classify each block by the piece
retained at its root (including an unmarked class). Given the vector
$n$ of class counts and $k$ free pairs on the same arm, a valid
return bound for $h > 0$ is
\[
 D_h(n, k) = \max\left\{\Gamma_h(n),\
  \min_{n_1 + n_2 = n}\max_{k_1 + k_2 = k}
  \sum_{j=1}^2 D_{h-1}(n_j, k_j)\right\},
\]
where each half has $2^{h-1}$ blocks and $\Gamma_h(n)$ is either a
whole-tournament floor or~$0$. Because the split $(n_1, n_2)$ of
marks is observed before assigning pairs $(k_1, k_2)$, the recursion
follows by induction; unmarked receipts are accounted for separately.
Number an eight-key block by
$0 < 1,\, 0 < 2 < 3,\, 0 < 4 < 5,\, 4 < 6 < 7$.

For four blocks, test~$2$, then~$6$ if~$2$ is low and~$4$ otherwise.
Two lows give a low quartet and four individual tests; two highs give
an upper quartet and pair while returning $0, 1$ immediately; a mixed
answer retains a low pair ($0, 2$ or $0, 4$, respectively), a high
pair, and an immediate pair, after which we test~$1$ and pool the
remaining tip ($3$ or~$5$) via~\eqref{tips}. Using values at most the targets of Table~\ref{tab:targets}, a marked
lower pair or triple earns $1.08$ or $2.57$ at height~$0$; two
neighboring marks earn $2.93$, $3.96$, or $5.572$ (two pairs, one of
each giving $E_*$ or $L$, or two triples); and four equal marks earn
$6.30$ or $11.39$.
We take $k = 0$, the conservative singleton floor $0.04412$ (below
$z_0 = 0.04480$), and $4.159$ for the upper quartet with a pair.

For eight blocks, test~$1$: after a low answer test~$5$, continuing
on high with~$6$ and on its low answer with~$7$; after a high first
answer test~$3$, continuing on high with~$2$, testing~$5$ in either
branch of~$2$, and testing~$7$ only if~$2$ and~$5$ were high. The ten
leaves of \file{parallel_upper/fold.py} give disjoint packings
certified by \file{interfaces.py} (for example, two initial lows
retain a lower quartet with root~$0$ and two immediate pairs). Count
marked lower quartets and allocate marked lower pairs as $k$: above
individual prices, each unmerged quartet paired with a pair adds
$0.16525$, while a complete group of $2, 4, 8$ quartets earns
$6.405, 13.24, 26.68$, respectively, less individual prices already
paid. This action requires the full $53.46$ threshold. The checker
\file{audit.py} independently enumerates all $3^4 + 3^8$ placements
for these two recursions.

\begingroup
\small
\raggedright
\setlength{\bibsep}{2pt plus 1pt}
\bibliographystyle{plainnat}
\bibliography{references}
\endgroup
\end{document}